\documentclass[10pt]{article}
\usepackage[preprint]{tmlr}
\usepackage{amsmath,amsfonts,bm}

\def\eqref#1{equation~\ref{#1}}
\def\1{\bm{1}}

\DeclareMathAlphabet{\mathsfit}{\encodingdefault}{\sfdefault}{m}{sl}
\SetMathAlphabet{\mathsfit}{bold}{\encodingdefault}{\sfdefault}{bx}{n}

\usepackage{url}
\usepackage{graphicx}
\usepackage{booktabs}
\usepackage{amsmath,amssymb}
\usepackage{array}
\usepackage{makecell}
\usepackage{enumitem}
\usepackage{xcolor}
\usepackage{subcaption}
\usepackage{multirow}
\usepackage{float}
\usepackage{placeins}
\usepackage{hyperref}
\hypersetup{
    hidelinks,
    pdftitle={Auditing Biological Plausibility Claims in Neural Architectures with Structural--Functional Connectomic Assays},
    pdfauthor={Yosuke Miyanishi, Toshihiro Ota, Keita Mitani}
}
\date{}
\AtBeginDocument{\setlength{\abovedisplayskip}{5pt plus 1pt minus 2pt}\setlength{\belowdisplayskip}{5pt plus 1pt minus 2pt}\setlength{\abovedisplayshortskip}{3pt plus 1pt minus 1pt}\setlength{\belowdisplayshortskip}{3pt plus 1pt minus 1pt}}
\title{\fontsize{16}{20}\selectfont Auditing Biological Plausibility Claims in Neural Architectures\\
with Structural--Functional Connectomic Assays}

\author{\name Yosuke Miyanishi, Toshihiro Ota, Keita Mitani}

\newcommand{\struct}{\mathrm{struct}}
\newcommand{\func}{\mathrm{func}}
\newcommand{\eff}{\mathrm{eff}}
\newcommand{\indeg}{k^{\mathrm{in}}}

\newcommand{\cv}{\mathrm{CV}}
\newcommand{\bridge}{\rho_{k,\tau}}
\newcommand{\one}{\mathbf{1}}
\newcommand{\mat}[1]{\mathbf{#1}}

\begin{document}
\raggedbottom
\maketitle
% The bundled TMLR style resets this header inside \maketitle.
\lhead{}
\renewcommand{\headrulewidth}{0pt}
\begin{abstract}
Biological plausibility matters to machine learning because biological analogies can suggest architectural priors, but those analogies require evidential checks before they are treated as scientific claims. Biological plausibility should not be treated as a scalar property of a neural architecture; it should be audited as a set of bounded claims. Claims that a neural architecture is biologically plausible usually mix several different hypotheses: the model may have brain-like fixed wiring, brain-like stimulus-conditioned activity, or a brain-like relationship between structure and dynamics. We propose a claim-specific audit protocol for separating these hypotheses. The protocol maps each claim to a measured object, metric, control, and failure mode, using exact-zero structural sparsity, degree heterogeneity, weighted reciprocity, spectral scale, intrinsic timescales, same-input visual representational alignment, structure--function bridge statistics, and targeted null models. We apply the audit to dense language models, visual Transformers, Transformer-equivalent Hopfield interpretations of attention, independently trained static-memory Hopfield architectures, Brain Dragon Hatchling (BDH), First-Order Reduced and Controlled Error (FORCE) recurrent networks, topology-constrained recurrent networks, and biological references from C.~elegans, mouse V1, MICrONS, and Allen Mouse resources. For Hopfield-related analyses, we separate two measured objects across language and vision: the retrieval matrix, which records where the model retrieves from, and the retrieved content, which records what representation is produced after retrieval. The resulting profile is mixed. Dense artificial-neural-network weights fail basic anatomical tests; same-input visual assays show above-random representation geometry but weak simple neural-response prediction; sparse recurrent baselines improve anatomical sparsity while their bridge statistics remain weak or negative; BDH exhibits a learned positive in-degree--timescale bridge across seeds, held-out text, permutation tests, and random-initialization controls; and independently trained static-memory Hopfield architectures show measured-object-dependent bridge formation: HopfieldLM is seed-variable, whereas ViTH shows positive routing bridges and negative retrieved-content bridges across seeds. We therefore interpret BDH as evidence for a functional structure--dynamics bridge under this assay, not as evidence of anatomical realism. The contribution is a framework for replacing broad ``brain-like'' language with bounded, metric-local biological-plausibility claims.
\end{abstract}

\section{Introduction}
\label{sec:introduction}

Biological plausibility is relevant to machine learning not only as a neuroscience criterion but also as a source of architectural priors, from local receptive-field hierarchies and recurrence to sparsity, associative memory, neuromodulation, and efficient adaptation. Biological plausibility is often argued by architectural analogy. Attention is compared to associative retrieval, recurrence to cortical feedback, sparse activation to neural coding, Hebbian-like plasticity to synaptic learning, and chaotic reservoirs to irregular neural dynamics. These analogies are valuable design intuitions, yet they leave the measured claim ambiguous. A system can have weak anatomical similarity and still share a functional signature; conversely, a sparse recurrent graph can resemble an anatomical graph while producing dynamics that diverge from neural recordings.

This paper treats biological plausibility as an empirical audit. The assay asks which biological claim is supported by which measurement. The audit has three main pillars. First, \emph{structural falsification}: do input-independent parameter or synapse graphs match basic anatomical statistics such as sparsity, degree heterogeneity, reciprocity, and spectral scale? Second, \emph{same-input controlled functional alignment}: when artificial models and biological recordings share a stimulus axis, do their timescales, representation geometry, and response predictivity align? Third, \emph{null-tested structure--function evidence}: does any correlation between structural in-degree and functional timescale survive permutation, random-initialization, shuffle, and held-out controls?

We evaluate structural and functional assays that can be computed from model parameters, model activity, and public biological references. The scope is deliberately narrower than a full theory of cortical computation, behavior, learning, or consciousness. No single metric is treated as a global measure of ``brain-likeness''; each conclusion is local to a claim, a measured object, a dataset, a metric, and a control. Here, \emph{claim-specific} means that broad biological-plausibility language is decomposed into distinct anatomical, functional-routing, representational-geometry, neural-predictive, and structure--function claims. An \emph{audit} means that each claim is paired with a measured object, metric, control, conclusion, and failure mode, so that the result can be reported as supported, contradicted, or outside the measurement scope.

The systems are chosen to make these distinctions explicit. Transformers \citep{vaswani2017attention} provide dense learned projection matrices and input-dependent attention. Modern Hopfield networks reinterpret attention as continuous associative-memory retrieval \citep{ramsauer2021hopfield,millidge2022universal}. We use two Hopfield settings: a same-parameter Hopfield interpretation of Transformer attention, meaning an algebraic re-expression of the existing attention computation as modern Hopfield retrieval, and independently trained static-memory Hopfield architectures for language and vision. In both settings we separate the retrieval matrix from the retrieved content, so language and vision use the same two measured-object roles even when their raw token, patch, or memory dimensions differ. First-Order Reduced and Controlled Error (FORCE) networks provide a controlled chaotic-RNN baseline related to Sompolinsky--Crisanti--Sommers (SCS) random-rate dynamics \citep{sompolinsky1988chaos,sussillo2009force}. Brain Dragon Hatchling (BDH) introduces sparse positive activations and adaptive interactions in a language model \citep{kosowski2025bdh}. Biological anchors include C.~elegans chemical synapses, mouse V1 responses from Sensorium, Allen visual-cortex recordings and projections, and MICrONS mouse visual-cortex data.

The contribution is a self-contained evaluation framework for turning broad biological-plausibility claims into falsifiable structural, functional, same-input, and null-model statements. Concretely, we provide:
\begin{itemize}[leftmargin=1.3em,noitemsep,topsep=2pt,parsep=0pt,partopsep=0pt]
    \item an integrated claim--evidence matrix that separates anatomical, functional, same-input, and bridge claims;
    \item an audit workflow with explicit measured objects, operations, metrics, controls, and failure modes;
    \item case studies spanning Transformers, Hopfield systems, BDH, FORCE/SCS-type reservoirs, topology-constrained RNNs, and biological references; and
    \item model-assessment guidance for reporting evidence as a multidimensional profile rather than a scalar ranking.
\end{itemize}
Table~\ref{tab:claim_evidence} shows the claim--evidence mapping tested with the audit workflow. Appendix~\ref{app:audit_protocol} gives the procedural version of the audit protocol.

\begin{table}[t]
\centering
\scriptsize
\caption{Integrated claim--evidence matrix and audit workflow. Each row specifies the claim family, measured object, audit operation, metric/control pair, positive interpretation, and boundary. The final report is a multidimensional profile rather than a biological-plausibility score.}
\label{tab:claim_evidence}
\resizebox{\linewidth}{!}{%
\begin{tabular}{p{0.13\linewidth}p{0.17\linewidth}p{0.21\linewidth}p{0.22\linewidth}p{0.18\linewidth}p{0.18\linewidth}}
\toprule
Claim type & Measured object & Audit operation & Metrics and controls & Claim supported by a positive result & Main limitation or failure mode \\
\midrule
Anatomical structure & Input-independent weight, synapse, projection, or recurrent graph & Build binary and weighted graphs from fixed matrices or synapses. & Exact-zero sparsity, in-degree coefficient of variation, reciprocity, spectral scale, density-matched and thresholded graph checks. & The fixed graph resembles a biological anatomical graph under the declared statistics. & Exact-zero sparsity is conservative for dense ANNs and should be supplemented with thresholded and null-model checks. \\
Functional state or routing & Activity traces, attention/retrieval maps, Granger-causality graphs, or Jacobian-derived effective graphs & Estimate autocorrelation timescales, activity correlations, routing maps, or effective connectivity under an input or autonomous condition. & Intrinsic timescales, activity correlations, effective graphs, same-input stimulus alignment where available. & The state-dependent dynamics or routing graph matches the declared biological functional statistic. & Activity-derived edges depend on input, state, threshold, and measurement modality. \\
Same-input brain alignment & Artificial and biological responses to the same visual image axis & Align the stimulus axis and compare response matrices without equating artificial channels and neurons. & Timescale statistics, RSA, CKA, cross-validated ridge predictivity, split-half V1 reliability, random-initialization controls. & Artificial and biological responses share representation geometry or response predictivity under the same stimulus order. & Representation geometry and neuron-wise prediction are distinct claims and can disagree. \\
Structure--function bridge & Association between structural in-degree and functional timescale & Pair a structural or effective in-degree vector with intrinsic timescales on the same node set. & $\bridge=\mathrm{corr}(\indeg,\tau)$, permutation nulls, trained-versus-random controls, seed and held-out checks. & The structural or effective graph constrains timescale in the hypothesized direction and survives relevant null controls. & A bridge statistic is correlational and requires sign, circuit, and control-specific interpretation. \\
\bottomrule
\end{tabular}%
}
\end{table}

\section{Related work and positioning}
\label{sec:related}

Related work is organized around the evidence types used by the audit: brain-inspired architecture and connectomic claims, metric provenance for structural and bridge tests, representational and neural-response alignment, and evaluation methodology.

\paragraph{Biological plausibility as an architectural design signal.} Biological ideas have shaped ML practice at multiple resolutions. At a high level, the neocognitron and CNN lineage translated visual-cortex-inspired local receptive fields, hierarchical feature extraction, and pooling into architectural design \citep{fukushima1980neocognitron,lecun1998gradient}. Recent bio-inspired adaptation methods make a more targeted use of biological motifs: FlyLoRA uses fly-olfactory-circuit-inspired sparse random projections and implicit routing to reduce task interference in parameter-efficient adaptation, while NeuroLoRA adds a context-aware neuromodulation gate for multi-task LoRA adaptation \citep{zou2025flylora,yang2026neurolora}. Surveys of neuroscience-inspired machine learning and biologically plausible computing similarly treat credit assignment, sparsity, neuromorphic constraints, and representation alignment as sources of algorithmic design ideas rather than as purely neuroscientific labels \citep{ororbia2024review,lv2024towards}. These examples motivate the audit: biological analogies can be useful design hypotheses, but their evidential status should be reported claim by claim rather than assumed from the analogy itself.

\paragraph{Brain-inspired architectures and connectomic claims.} Transformers \citep{vaswani2017attention}, modern Hopfield networks \citep{ramsauer2021hopfield,millidge2022universal}, chaotic recurrent networks \citep{sompolinsky1988chaos,sussillo2009force}, and BDH \citep{kosowski2025bdh} each motivate a different biological analogy. Biological connectome resources such as C.~elegans synapse counts \citep{varshney2011structural,cook2019whole}, Allen Mouse projections \citep{oh2014mesoscale}, MICrONS visual-cortex reconstructions \citep{microns2025functional}, and topology-timescale theory \citep{zenari2026topological} provide reference structures and activities. Our focus is the evidence each analogy requires: fixed wiring, activity-derived function, stimulus-aligned neural response, or a structure--function bridge. Importantly, our experiments assess only a dot-product, softmax-retrieval subclass of modern Hopfield networks within a wider family that includes dense associative memories, hidden-neuron realizations of higher-order interactions, simplicial Hopfield networks, and sparse skeleton-based constructions \citep{krotov2016dense,krotov2021large,burns2023simplicial,dohmatob2023different}.

\paragraph{Metric provenance for biological-plausibility tests.} The structural statistics used here come from connectome analysis. Sparsity, degree distributions, hubness, reciprocity, and spectral scale summarize whether a graph has the sparse, directed, heterogeneous organization seen in cellular and mesoscale connectomes \citep{varshney2011structural,cook2019whole,oh2014mesoscale,microns2025functional}. These metrics are suitable for anatomical plausibility claims because they operate on input-independent adjacency or weight matrices. They do not, by themselves, establish brain-like activity or neural-response prediction.

\paragraph{Topology, recurrence, and intrinsic timescales.} Intrinsic timescales vary across cortical areas and cell populations, and recurrent-circuit models link slow dynamics to recurrent coupling, hierarchy, and eigenmode structure \citep{murray2014hierarchy,runyan2017distinct,chaudhuri2015large,schmidt2018multi}. Recent topology-timescale theory further suggests that graph structure can shape the distribution of dynamical timescales \citep{zenari2026topological}. These results motivate an in-degree--timescale bridge assay: we ask whether nodes with higher structural or effective input have systematically longer or shorter intrinsic timescales. The sign is treated as circuit-dependent rather than automatically favorable.

\paragraph{Representational alignment and neural prediction.} Representational similarity analysis (RSA) compares response geometry across matched stimuli \citep{kriegeskorte2008rsa}, while centered kernel alignment (CKA) compares centered representation matrices \citep{kornblith2019similarity}. Recent work on representational alignment and brain alignment emphasizes that geometry, encoding, decoding, and behavioral alignment are related but distinct targets \citep{sucholutsky2025aligned,oota2025brain}. This distinction is central here: same-input RSA and CKA above random controls support a representation-geometry claim, whereas cross-validated linear $R^2$ tests a neuron-wise encoding claim.

\paragraph{Neural benchmarks, scaling laws, and Brain-Score.} Brain-Score is the closest benchmark-style reference point because it combines neural and behavioral benchmarks to evaluate how well artificial vision models match brain measurements \citep{schrimpf2018brain,schrimpf2020integrative}. Closely related scaling-law work evaluates how task-optimized visual models align with the primate ventral stream across V1, V2, V4, IT, and behavior, finding that behavioral alignment continues to scale while neural alignment saturates, and that inductive biases and dataset quality change compute efficiency \citep{gokce2025scaling}. That work asks how scaling and training choices affect visual-brain alignment. Our paper asks a different measurement-validity question: whether an architecture's biological-plausibility claim is anatomical, representational, neural-predictive, routing/content, or bridge evidence. Thus we treat Brain-Score-style neural and behavioral predictivity as one claim family within a broader audit profile, keeping it separate from anatomical structure, functional routing, and structure--function bridge evidence.

\paragraph{Scope relative to brain-alignment surveys.} Recent surveys and perspectives provide broad maps of encoding, decoding, and representational-alignment methodology \citep{sucholutsky2025aligned,oota2025brain}. The present paper is narrower and more diagnostic. It does not survey every brain-recording modality, decoding architecture, or behavioral-alignment result. Instead, it uses the alignment literature to ask a measurement-validity question: when an ML paper says an architecture is biologically plausible, which operational claim is actually being supported?

\paragraph{Evaluation frameworks, audits, and proxy validity.} Evaluation papers often succeed by making measurement assumptions explicit. Graph-explainer benchmarks distinguish what is true to the model from what is merely true to the data \citep{monti2024true}; graph-aware evaluation frameworks formalize what an evaluation protocol must preserve \citep{zhao2024agale}; and model-auditing studies emphasize human-understandable dimensions and factor disentanglement \citep{gannamaneni2025detecting,alsahili2025data}. Probe and bias-evaluation work also shows that proxy measurements can create artifacts when the target claim is specified loosely \citep{kohankhaki2026template}. We adopt the same measurement-validity stance for biological plausibility: each proxy is tied to a claim, a control, and a limitation. The contribution is an evaluation protocol that extends audit-style machine-learning methodology to biological-plausibility claims.

\paragraph{Metric-local comparisons.} A claim-specific audit can still support local comparative statements. The form of the statement is always ``model X is closer to reference Y under metric M and control C.'' Such statements are reported after the relevant measurements below, because the direction of a metric can depend on circuit type, stimulus condition, and null model.

\section{Definitions and notation}
\label{sec:definitions}

\paragraph{Abbreviations.} ANN means artificial neural network. RNN means recurrent neural network. BDH means Brain Dragon Hatchling. FORCE means First-Order Reduced and Controlled Error, a learning procedure for controlling chaotic RNNs. SCS means Sompolinsky--Crisanti--Sommers, the classical random rate-RNN model of chaos. V1 means primary visual cortex. V1T denotes a Transformer-based model used here as a visual model for V1 response prediction. HopfieldLM denotes an independently trained static-memory Hopfield language model. ViTH denotes an independently trained visual Hopfield model. MICrONS means Machine Intelligence from Cortical Networks. EM means electron microscopy. CV means coefficient of variation. HWHM means half-width at half-maximum; here we use the first half-height crossing of an autocorrelation curve. GC means Granger-causality. ER means Erdos--Renyi. E/I means excitatory/inhibitory. RSA means representational similarity analysis. RDM means representational dissimilarity matrix. CKA means centered kernel alignment. SD means standard deviation.

\paragraph{Same-parameter Hopfield interpretation.} We use this phrase for an algebraic re-expression of the attention computation in a fixed trained Transformer or V1T parameter setting as modern Hopfield retrieval. It refers to the input-conditioned retrieval matrix and returned content computed from the model's existing query, key, and value projections. It does not denote a separately trained Hopfield network, a new learned memory bank, or an additional anatomical weight matrix. HopfieldLM and ViTH are different: they are independently trained architectures with learned static memory banks and their own parameters.

\paragraph{Architectural wiring.} Architectural wiring is the coarse design skeleton: for example, a residual stream in a Transformer, recurrence in an RNN, feedback in FORCE, or sparse latent particles in BDH. It is useful for description but is too coarse to be a node-level connectome.

\paragraph{FORCE/SCS reservoir baseline.} We treat FORCE as an SCS-type chaotic rate-RNN baseline because, when task input and readout feedback are removed, the FORCE generator reduces to an SCS random rate network. In the closed-loop setting, readout feedback adds a low-rank controlled perturbation to this random recurrent generator. Appendix~\ref{app:force_scs} gives the formal reduction and specifies which structural and functional objects are audited for FORCE.

\paragraph{Structural/anatomical-like connectome.} A structural graph is input-independent. Given a weight or synapse-count matrix $\mat{W}$, the binary and weighted structural graphs are
\begin{equation}
    \mat{A}^{\struct}_{ij}=\one[|\mat{W}_{ij}|>0], \qquad
    \mat{S}^{\struct}_{ij}=\mat{W}_{ij}.
\end{equation}
For biology, $\mat{W}$ may be a synapse-count matrix, projection-strength matrix, or EM-derived weighted adjacency. For ANNs, $\mat{W}$ may be a learned projection, recurrent matrix, feedback matrix, memory matrix, or mask. A Transformer attention matrix is not structural under this definition because it changes with input.

\paragraph{Functional/effective connectome.} A functional graph is derived from activity or state-dependent routing. If $h_i(t)$ is the activity of unit $i$, a correlation-based functional graph is
\begin{equation}
    \mat{F}^{\func}_{ij}=\mathrm{corr}_t(h_i(t),h_j(t)).
\end{equation}
A local effective graph can be defined by a Jacobian,
\begin{equation}
    \mat{J}^{\eff}_{ij}(t)=\frac{\partial h_i(t+1)}{\partial h_j(t)},
\end{equation}
or by a perturbation response. A GC graph is a directed functional graph inferred from whether one time series improves prediction of another. For the Transformer-equivalent Hopfield interpretation, structural metrics are shared with the Transformer and functional metrics can be taken from the input-conditioned retrieval graph. For independently trained Hopfield architectures, the learned static memory bank is treated as a structural parameter object. For attention and modern Hopfield retrieval, the input-conditioned routing graph is
\begin{equation}
    \mat{R}(x)=\mathrm{softmax}\left(\beta \mat{Q}(x)\mat{K}(x)^{\top}\right),
\end{equation}
where $\mat{Q}$ and $\mat{K}$ are query and key matrices and $\beta$ is an inverse-temperature or scaling factor. In the Hopfield interpretation, $\mat{R}$ is a retrieval distribution over memories. We use the terms \emph{retrieval matrix} and \emph{retrieval distribution} for this row-stochastic routing object.

The retrieved-content axis is distinct. If $\mat{V}(x)$ is the value or content matrix associated with the keys, the retrieved content is
\begin{equation}
    \mat{C}(x)=\mat{R}(x)\mat{V}(x).
\end{equation}
For an independently trained static-memory Hopfield layer with learned memory bank $\mat{M}$, the corresponding objects are
\begin{equation}
    \mat{R}_{M}(x)=\mathrm{softmax}\left(\beta \mat{Q}(x)\mat{M}^{\top}\right),
    \qquad
    \mat{C}_{M}(x)=\mat{R}_{M}(x)\mat{M}.
\end{equation}
Thus all Hopfield-related experiments expose two measurement axes: where retrieval is directed, $\mat{R}$ or $\mat{R}_{M}$, and what content is returned, $\mat{C}$ or $\mat{C}_{M}$. A Transformer hidden state is treated as a separate optional baseline because it also includes residual mixing, normalization, output projection, and feed-forward transformations.

\paragraph{Intrinsic timescale and bridge statistic.} For each unit, we compute the normalized autocorrelation $C_i(\ell)$ across time, token index, image presentation, or another ordered input axis. The intrinsic timescale $\tau_i$ is the first lag $\ell$ at which $C_i(\ell)\leq 0.5$. If the curve does not cross within the finite measurement window, $\tau_i$ is set to the maximum lag and the unit contributes to the ceiling fraction. The structure--function bridge statistic is
\begin{equation}
    \bridge=\mathrm{corr}\left(\indeg_i,\tau_i\right),
\end{equation}
where $\indeg_i$ is weighted in-degree when a structural matrix is available. A positive bridge means structurally higher-input units tend to have longer intrinsic timescales.

\section{Systems compared}
\label{sec:systems}

Table~\ref{tab:objects} summarizes the structural and functional objects audited for each system. Table~\ref{tab:retrieval_axes} lists the matched Hopfield retrieval axes that keep language and visual analyses comparable.

\begin{table}[!htbp]
\centering
\scriptsize
\setlength{\tabcolsep}{3pt}
\renewcommand{\arraystretch}{0.88}
\caption{Objects compared in the assay. Structural graphs are input-independent. Functional graphs are measured from activity, routing, or effective connectivity. The Hopfield rows are limited to the dot-product, softmax-retrieval subclass audited here.}
\label{tab:objects}
\begin{tabular}{p{2.35cm}p{3.0cm}p{3.25cm}p{3.0cm}}
\toprule
System & Structural graph & Functional graph & Input or activity axis \\
\midrule
Language Transformer & Learned query, key, value, output, and multilayer-perceptron matrices & Hidden-state activations; token-to-token retrieval matrices and retrieved content from attention blocks & TinyShakespeare byte sequence \\
Same-parameter Hopfield interpretation & Same learned matrices as the Transformer in this instantiation & Same-parameter token-to-token retrieval matrix $\mat{R}$ and retrieved content $\mat{C}=\mat{R}\mat{V}$ & TinyShakespeare byte sequence \\
HopfieldLM (trained) & Learned static memory bank $\mat{M}$ and residual language-model parameters & Token-to-memory retrieval matrix $\mat{R}_{M}$ and retrieved memory content $\mat{C}_{M}=\mat{R}_{M}\mat{M}$ & TinyShakespeare byte sequence \\
BDH language model & Learned dense embedding and encoder matrices; sparse latent activity states & Sparse activation correlations and unit timescales & TinyShakespeare byte sequence \\
FORCE language-domain reservoir & Random recurrent matrix $J$ with small structural sparsity from the zero diagonal and fixed input projection $W_{\mathrm{in}}$ & Reservoir correlations, effective dynamics, and token-indexed timescales & TinyShakespeare byte sequence (same 512 tokens as the language baselines, injected through $W_{\mathrm{in}}\in\mathbb{R}^{N\times256}$) \\
V1T-Transformer & Visual Transformer weights, represented by key projection matrices & Hidden activations; patch-to-patch retrieval matrices and retrieved content from attention blocks & GrayImageNet images from Sensorium \\
V1T-Hopfield interpretation & Same V1T weights; same-parameter Hopfield interpretation & Same-parameter patch-to-patch retrieval matrix $\mat{R}$ and retrieved content $\mat{C}=\mat{R}\mat{V}$ & GrayImageNet images from Sensorium \\
ViTH (trained) & Learned static visual memory bank $\mat{M}$ and visual Hopfield parameters & Patch-to-memory retrieval matrix $\mat{R}_{M}$ and retrieved memory content $\mat{C}_{M}=\mat{R}_{M}\mat{M}$ & GrayImageNet images from Sensorium \\
Sensorium V1 & No anatomical matrix used in this assay & Two-photon calcium activity from mouse V1 & Same GrayImageNet images \\
FORCE-visual & Reservoir matrix driven by V1T visual features & Reservoir timescales and bridge & Same GrayImageNet image order \\
Dale's-law RNN & E/I-constrained sparse recurrent matrix & Reservoir timescales and bridge & Synthetic recurrent trajectory \\
Barrel-cortex RNN & Sparse recurrent matrix based on barrel-cortex-style topology & Reservoir timescales and bridge & Synthetic recurrent trajectory \\
C. elegans & Chemical synapse-count matrix & Calcium timescales and GC effective graph in separate functional reference & Neural time series \\
MICrONS and Allen Mouse & Cellular EM subgraph or mesoscale projection matrix & Fluorescence or two-photon timescales in separate functional references & Visual cortical activity \\
\bottomrule
\end{tabular}
\end{table}

\begin{table}[t]
\centering
\footnotesize
\caption{Matched retrieval axes for Hopfield-related experiments. The raw tensor shapes differ across token-to-token, patch-to-patch, token-to-memory, and patch-to-memory settings, but each experiment exposes the same two conceptual objects: a retrieval matrix and retrieved content. The full hidden state or block output is a separate baseline that also contains residual and feed-forward transformations.}
\label{tab:retrieval_axes}
\resizebox{\linewidth}{!}{%
\begin{tabular}{p{2.15cm}p{2.45cm}p{4.1cm}p{4.1cm}p{3.25cm}}
\toprule
Modality & System & Retrieval matrix axis & Retrieved-content axis & Optional hidden-state baseline \\
\midrule
Language & Transformer / same-parameter Hopfield interpretation & Token-to-token $\mat{R}_{l}(x)=\mathrm{softmax}(\beta\mat{Q}_{l}\mat{K}_{l}^{\top})$ & Token content $\mat{C}_{l}(x)=\mat{R}_{l}(x)\mat{V}_{l}(x)$, optionally after output projection & Layer hidden state or post-block residual state \\
Language & HopfieldLM & Token-to-memory $\mat{R}_{M,l}(x)=\mathrm{softmax}(\beta\mat{Q}_{l}\mat{M}_{l}^{\top})$ & Memory-retrieved content $\mat{C}_{M,l}(x)=\mat{R}_{M,l}(x)\mat{M}_{l}$ & Post-layer residual state \\
Vision & V1T / same-parameter Hopfield interpretation & Patch-to-patch $\mat{R}_{l}(x)=\mathrm{softmax}(\beta\mat{Q}_{l}\mat{K}_{l}^{\top})$ & Patch content $\mat{C}_{l}(x)=\mat{R}_{l}(x)\mat{V}_{l}(x)$, optionally after output projection & Layer or block output activations \\
Vision & ViTH & Patch-to-memory $\mat{R}_{M,l}(x)=\mathrm{softmax}(\beta\mat{Q}_{l}\mat{M}_{l}^{\top})$ & Memory-retrieved visual content $\mat{C}_{M,l}(x)=\mat{R}_{M,l}(x)\mat{M}_{l}$ & Post-layer visual representation \\
\bottomrule
\end{tabular}%
}
\end{table}

\section{Metrics}
\label{sec:metrics}

For a structural matrix $\mat{W}$ with $N$ target nodes, we compute exact-zero sparsity $1-|E|/(NM)$, mean in-degree, $\cv(\indeg)=\mathrm{std}(\indeg_i)/\mathrm{mean}(\indeg_i)$, weighted reciprocity $\mathrm{corr}(\{W_{ij}:i\neq j\},\{W_{ji}:i\neq j\})$ for square matrices, and the spectral radius $\max_k |\lambda_k(\mat{W})|$ for square matrices. Rectangular matrices are summarized by an analogous singular-value scale in the detailed analysis but the main tables use square representatives whenever possible.

These structural metrics are used as anatomical tests because they evaluate properties of fixed wiring. Exact-zero sparsity asks whether edges are physically or parametrically absent; in-degree coefficient of variation measures hubness and degree heterogeneity; reciprocity measures bidirectional organization; and spectral scale summarizes the linear gain available to recurrent or square projection matrices. A model can score well on one of these axes while failing another, so we interpret each statistic locally. For example, sparse topology-constrained recurrent networks are more anatomically plausible than dense Transformer weights with respect to exact-zero sparsity, while their functional bridge statistics may still disagree with biological references.

For a functional trace, we compute mean $\tau$, $\cv(\tau)$, the fraction of units at the maximum lag, and the bridge statistic $\bridge$. For same-input visual comparison we keep the unit of $\tau$ explicit: image presentations for artificial visual models, seconds for biological calcium activity, and tokens for language baselines. These units are not numerically interchangeable; the comparison is intended to align the input axis, not to equate calcium seconds with token lags.

For same-input visual brain alignment, we additionally compute three standard representational metrics. RSA is the Spearman correlation between an artificial representation's RDM and the V1 calcium-response RDM over the same images. CKA is the centered-kernel alignment between artificial and biological response matrices after centering samples and features. Linear predictivity is measured by cross-validated ridge regression from artificial features to V1 responses; we report coefficient of determination $R^2$ and Pearson correlation $r$ between predicted and observed responses. A split-half RSA of the V1 responses gives a noise-ceiling reference for representation-level reliability. For RSA and CKA random-initialization controls, we report descriptive random-control $z$ scores,
\begin{equation}
    z_{\mathrm{ctrl}}=\frac{s_{\mathrm{trained}}-\mu_{\mathrm{random}}}{\sigma_{\mathrm{random}}},
\end{equation}
where $s_{\mathrm{trained}}$ is the trained score and $\mu_{\mathrm{random}}$ and $\sigma_{\mathrm{random}}$ are the mean and standard deviation across five random initializations. These values summarize separation from the random-initialization controls; they are descriptive effect sizes rather than formal $p$ values.

We also evaluate robustness. Thresholded-weight graphs at matched sparsity ask whether dense ANN weights can be made biologically similar merely by pruning small magnitudes. Activation-correlation graphs ask whether functional graphs, rather than parameter graphs, have biological-like sparsity or degree heterogeneity. ER nulls randomize edge placement at matched density, shuffle nulls preserve a weight distribution while randomizing placement, and bridge-permutation nulls randomize the assignment between structural in-degree and functional timescale.

\begin{table}[t]
\centering
\footnotesize
\caption{Metric interpretation guide. Each metric supports a bounded claim and leaves specific claims unsupported. The table makes metric validity explicit by pairing each metric family with unsupported claims and primary controls.}
\label{tab:metric_boundaries}
\resizebox{\linewidth}{!}{%
\begin{tabular}{p{0.18\linewidth}p{0.31\linewidth}p{0.31\linewidth}p{0.16\linewidth}}
\toprule
Metric family & What a positive result supports & What it does not support by itself & Primary control \\
\midrule
Exact-zero structural statistics & The fixed graph has sparse, heterogeneous, reciprocal, or spectrally comparable support under the declared node definition. & Brain-like activity, neural prediction, causal mechanism, or biological cell-type organization. & Biological and density-matched graph references \\
Functional timescales and activity graphs & The measured activity has similar temporal persistence, heterogeneity, or state-dependent connectivity. & Anatomical realism of the parameter matrix or equivalence of artificial units and neurons. & Input-order, state, and threshold checks \\
RSA and CKA & Population response geometry over matched stimuli is above baseline or above random-model controls. & Accurate prediction of individual neural responses or shared mechanism. & Split-half reliability and random initializations \\
Cross-validated ridge predictivity & A calibrated linear readout from model features predicts held-out neural responses. & Representational similarity under nonlinear transforms or causal equivalence. & Held-out images and regularization control \\
In-degree--timescale bridge & Higher-input units have longer or shorter timescales than expected under a permutation null. & A universal sign of biological plausibility, because bridge direction is circuit-dependent. & Permutation, seed, and trained-versus-random controls \\
\bottomrule
\end{tabular}%
}
\end{table}

These metrics validate operational judgments rather than ontological biologicalness. A supported result means that a specified claim is supported under metric $M$, measured object $O$, reference class $R$, and control $C$; it does not certify that a complete architecture is globally biological. This is why the metric table lists both what each positive result supports and what it cannot support by itself.

For retrieval analyses, every bridge or alignment statistic is tied to one of the two objects in Table~\ref{tab:retrieval_axes}. A statistic computed from $\mat{R}$ is interpreted as evidence about routing or memory selection. A statistic computed from $\mat{C}$ is interpreted as evidence about the retrieved content that enters the rest of the block. A statistic computed from a hidden state $\mat{H}$ is reported as a separate hidden-state baseline rather than as a Hopfield retrieval statistic.

\section{Experimental protocol}
\label{sec:protocol}

The language-domain analysis uses a short byte sequence from TinyShakespeare as a common ordered input for the language Transformer, the Transformer-equivalent modern Hopfield interpretation, the independently trained HopfieldLM static-memory model, BDH, and the FORCE language-domain reservoir. The FORCE reservoir receives the identical 512-token TinyShakespeare byte sequence through a fixed random input projection $W_{\mathrm{in}}\in\mathbb{R}^{N\times256}$ with seed 42, so its language-domain bridge is evaluated on the same token axis as the other language models. The visual same-input analysis uses 500 GrayImageNet images from the Sensorium mouse V1 benchmark. Those images are presented to V1T-Transformer, the V1T-Hopfield interpretation, the independently trained ViTH static-memory model, and the visually driven FORCE reservoir; the Sensorium V1 biological reference is the two-photon calcium response to the same image axis. For the brain-alignment metrics we use a subsampled set of 1000 V1 neurons and the same 500-image axis.

The Hopfield-related experiments are reported with matched measurement axes rather than with a modality-specific mixture of objects. In language, the retrieval matrix is token-to-token for the Transformer-equivalent Hopfield interpretation and token-to-memory for HopfieldLM; in vision, it is patch-to-patch for the V1T-Hopfield interpretation and patch-to-memory for ViTH. The retrieved-content axis applies the corresponding retrieval matrix to value vectors or learned memory slots. The resulting comparison is not based on equal raw tensor shapes, but on equal measured-object roles: routing over available memories versus the content returned by that routing.

We include intervention controls targeted at the main failure modes. For BDH, we evaluate three training seeds, saved every 300 updates, and compute bridge statistics on both a training split and a held-out test split. For visual models, we compare trained V1T-Transformer and V1T-Hopfield representations with random-initialization controls, image-order shuffles that preserve the set of images but disrupt sequential order, and a Hopfield key-weight row shuffle that perturbs the retrieval matrix in the same-parameter Hopfield interpretation. The separately trained ViTH rows provide an architecture-level Hopfield comparison with a learned static memory bank. For biological references without matched stimulus alignment in the experiment, we keep the comparison explicitly separate. C. elegans, Allen visual cortex, and MICrONS fluorescence provide biological functional references; C. elegans, MICrONS EM, and Allen Mouse projection matrices provide anatomical references. When a biological structural matrix and functional trace do not come from the same exact measurement under the same stimuli, we report them as reference anchors rather than as a same-input claim. A consolidated list of seed counts, control counts, stimulus counts, and training-snapshot settings is provided in Appendix Table~\ref{tab:appendix_settings}. Our code is available online\footnote{\url{https://anonymous.4open.science/r/empirical-biological-plausibility-7C5A}}.

\section{Results}
\label{sec:results}

This section first summarizes the overall audit profile, then reports structural falsification, same-input visual functional alignment, neural-response alignment, biological functional anchors, robustness to graph construction, null-model bridge tests, two-mode Hopfield retrieval analyses, and learning/input controls.

\subsection{Overall audit profile: broad analogies resolve into metric-local verdicts}
\label{sec:overall_audit_profile}

Table~\ref{tab:audit_verdicts} summarizes the main purpose of the audit before the metric-specific details. The same architecture can receive different verdicts for different claim families. For example, BDH is contradicted as an anatomical-connectome claim under exact-zero sparsity, yet supported as a learned effective bridge claim under seed, held-out, random-initialization, and permutation controls. Likewise, a visual model can be supported as a representation-geometry match by RSA and CKA while being contradicted as a simple neuron-wise response predictor by negative cross-validated $R^2$. The table is not a leaderboard; it is a map from ordinary biological analogy language to the measured object and evidential boundary used below.

\begin{table}[t]
\centering
\footnotesize
\caption{Audit verdicts for common biological-plausibility statements. The audit resolves broad analogies into claim family, measured object, metric/control, and verdict. ``Limited support'' means support only for the declared measured object and metric, not for a global biological-plausibility claim.}
\label{tab:audit_verdicts}
\resizebox{\linewidth}{!}{%
\begin{tabular}{p{0.23\linewidth}p{0.18\linewidth}p{0.20\linewidth}p{0.22\linewidth}p{0.20\linewidth}}
\toprule
Broad statement & Claim family & Measured object & Metric and control & Audit verdict \\
\midrule
Dense ANN weights are brain-like wiring. & Anatomical structure & Input-independent parameter support graph & Exact-zero sparsity and degree heterogeneity against biological and sparse-RNN references & Contradicted for anatomical wiring. \\
Visual Transformer or same-parameter Hopfield representations are V1-like. & Same-input representation geometry & Artificial and Sensorium V1 responses to the same image axis & RSA and CKA against random-initialization controls and V1 split-half ceiling & Limited support for representation geometry. \\
Visual features predict V1 neural responses. & Same-input neural prediction & Cross-validated linear mapping from features to V1 responses & Ridge-regression $R^2$ on held-out images & Contradicted under the current simple linear readout. \\
BDH is biologically plausible. & Structure--function bridge, not anatomy & Learned effective graph and unit timescales & Bridge statistic with seeds, held-out split, initialization, and permutation nulls & Supported only as learned bridge evidence; contradicted as dense anatomical wiring. \\
Hopfield retrieval is biologically plausible. & Functional routing and content & Retrieval matrix $\mat{R}$ or $\mat{R}_M$ and retrieved content $\mat{C}$ or $\mat{C}_M$ & Separate $B_P$ and $B_C$ bridge statistics, seed checks, and shuffles & Must be split by measured object; no scalar Hopfield verdict. \\
The learning rule is biologically plausible. & Learning-rule mechanism & Optimizer and credit-assignment mechanism & Not audited here; training trajectories are controls for learned effects only & Outside the measurement scope. \\
\bottomrule
\end{tabular}%
}
\end{table}

\subsection{Structural metrics falsify anatomical realism for dense ANN weights}

Table~\ref{tab:main_summary} gives the compact audit profile and shows how the main claims separate. The strongest structural conclusion is that dense Transformer, same-parameter Hopfield interpretation, HopfieldLM, ViTH, and BDH parameter matrices have exact-zero sparsity near zero and degree CV near zero. Biological anatomical references are sparse and degree-heterogeneous: C. elegans has sparsity $0.955$ and in-degree CV $0.859$, MICrONS has sparsity $0.992$ and in-degree CV $0.977$, and Allen Mouse has sparsity $0.912$ and in-degree CV $0.543$. The Dale's-law and barrel-cortex recurrent baselines move toward biological structure because they are explicitly sparse, with sparsities $0.850$ and $0.930$.

These values justify metric-local comparisons. On exact-zero sparsity alone, the barrel-cortex-inspired and Dale's-law recurrent networks are much closer to biological anatomy than the dense Transformer, same-parameter Hopfield interpretation, HopfieldLM, ViTH, or BDH matrices. On degree heterogeneity, the barrel-cortex-inspired RNN is also closer to C.~elegans and MICrONS than the dense ANNs. The bridge and functional assays below give a different ordering, which is exactly why the audit reports a profile rather than a single ranking.

\begin{table}[H]
\centering
\footnotesize
\caption{Compact audit profile across structural, functional, and bridge axes. Empty cells indicate that the metric is not defined for that object or was not measured in the same way. Sparsity is exact-zero sparsity unless otherwise stated. The $\tau$ unit column records each native measurement unit; mean $\tau$ values are not numerically comparable across tokens, image presentations, seconds, and synthetic time steps. HopfieldLM (trained) is an independently trained residual language model that replaces dynamic keys with a learned static memory bank and is evaluated on TinyShakespeare across three seeds. ViTH (trained) is the visual analogue trained on Sensorium with a learned static memory bank. For Hopfield-related rows with two values in the bridge column, the values are $B_P/B_C$ from the two-mode retrieval analysis; Table~\ref{tab:two_modes} gives means and standard deviations across seeds.}
\label{tab:main_summary}
\resizebox{\linewidth}{!}{%
\begin{tabular}{lrrrrrrlr}
\toprule
System & Sparsity & CV in-degree & Reciprocity & Spectral & Mean $\tau$ & CV $\tau$ & $\tau$ unit & Bridge \\
\midrule
Transformer & 0.000 & 0.000 & 0.0018 & 0.280 & 0.6066 & 0.1687 & tokens & $-0.0352$ \\
Same-parameter Hopfield interpretation & 0.000 & 0.000 & 0.0018 & 0.280 & -- & -- & tokens & $+0.012/+0.003$ \\
BDH & 0.000 & 0.000 & 0.0031 & 0.471 & 0.5154 & 0.2133 & tokens & $0.165\pm0.006$ \\
HopfieldLM (trained) & 0.000 & 0.000 & -- & -- & 0.4976 & 0.0729 & tokens & $+0.093/+0.032$ \\
FORCE (TinyShakespeare) & 0.002 & 0.000 & 0.0039 & 2.060 & 49.786 & 0.027 & tokens & $-0.0155$ \\
\midrule
C.\ elegans anatomy & 0.955 & 0.859 & 0.1398 & 238.029 & 17.3055 & 0.5263 & seconds & $-0.0590$ \\
C.\ elegans GC effective graph & 0.290 & 0.270 & 0.4418 & 37.747 & 17.3055 & 0.5263 & seconds & $-0.3705$ \\
MICrONS anatomy & 0.9917 & 0.977 & 0.0082 & 2405.875 & NA & NA & NA & NA \\
Allen Mouse anatomy & 0.9118 & 0.543 & 0.2231 & 1.479 & NA & NA & NA & NA \\
Allen functional reference & NA & NA & NA & NA & 0.1058 & 1.4254 & seconds & $-0.6616$ \\
MICrONS functional reference & NA & NA & NA & NA & 1.7326 & 0.6990 & seconds & $+0.0185$ \\
\midrule
V1T-Transformer & 0.000 & 0.000 & NA & 0.0003 & 0.5874 & 0.0748 & img-pres & $-0.0180$ \\
V1T-Hopfield interpretation & 0.000 & 0.000 & NA & 0.0003 & 0.5931 & 0.0812 & img-pres & $-0.094/+0.061$ \\
ViTH (trained) & 0.000 & 0.000 & NA & NA & 0.6060 & 0.0906 & img-pres & $+0.130/-0.253$ \\
Sensorium V1 & NA & NA & NA & NA & 0.2563 & 0.0593 & seconds & NA \\
FORCE-visual & 0.002 & 0.000 & $-0.0002$ & 2.127 & 3.6614 & 0.2534 & img-pres & $-0.0090$ \\
Dale's-law RNN & 0.850 & 0.0818 & 0.0495 & 3.806 & 8.9803 & 0.3154 & time-steps & $-0.2908$ \\
Barrel-cortex RNN & 0.930 & 0.5554 & $-0.0332$ & 1.674 & 14.6366 & 0.4331 & time-steps & $-0.0480$ \\
\bottomrule
\end{tabular}

}
\end{table}

\FloatBarrier
\subsection{Same-input controlled visual assay separates timescale profiles}

\begin{figure}[t]
    \centering
    \includegraphics[width=0.98\linewidth]{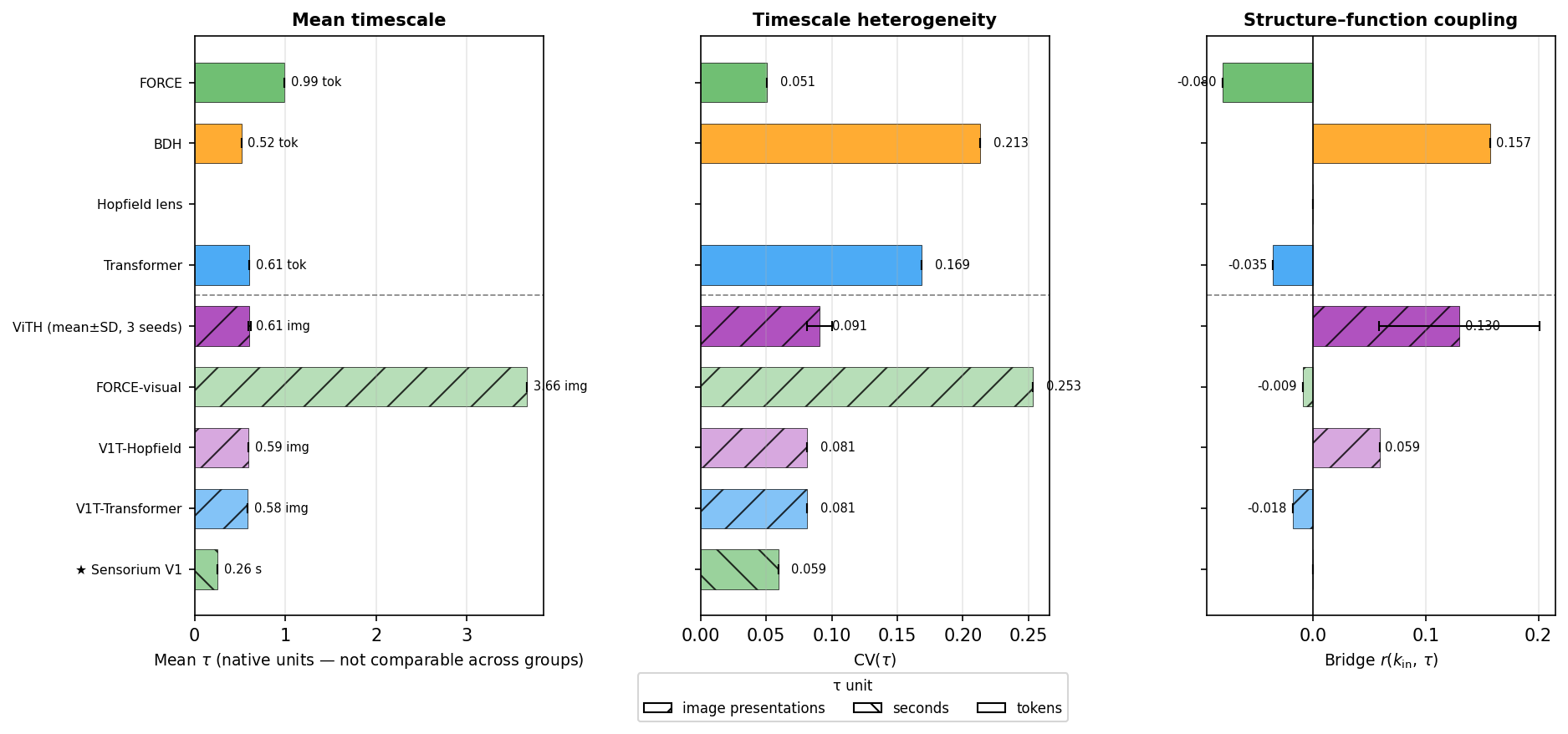}
    \caption{Same-input alignment on GrayImageNet stimuli and reference language baselines. The left plot reports mean intrinsic timescale $\tau$ in each row's native unit, so values should not be compared numerically across image presentations, seconds, tokens, or recurrent time steps. The middle plot reports timescale heterogeneity, $\cv(\tau)$, and the right plot reports the bridge statistic $\bridge=\mathrm{corr}(\indeg,\tau)$. Hatching marks the unit group, and ViTH error bars show sample SD across three independently trained seeds.}
    \label{fig:same_input}
\end{figure}

Figure~\ref{fig:same_input} and Table~\ref{tab:same_input_layers} provide the controlled same-input visual assay. V1T-Transformer, the V1T-Hopfield interpretation, ViTH, Sensorium V1, and FORCE-visual are evaluated along the same GrayImageNet image-presentation axis. This does not make all units physically comparable: the artificial models' $\tau$ values are measured in image presentations, whereas Sensorium V1 calcium $\tau$ is measured in seconds. It does, however, remove a major confound by aligning the stimulus sequence.

\begin{center}
\fbox{\begin{minipage}{0.93\linewidth}
\textbf{Interpretation of the same-input assay.} This experiment is a controlled functional assay, not a claim that the artificial models are accurate neural encoders. The image axis is shared across models and V1 recordings, which makes representation geometry, timescale, and simple linear predictivity comparable. It does not make artificial channels, reservoir units, and biological neurons ontologically identical.
\end{minipage}}
\end{center}

V1T-Transformer layers have mean $\tau$ values from $0.583$ to $0.593$ image presentations and low heterogeneity, with CV from $0.068$ to $0.081$. V1T-Hopfield same-parameter rows in Table~\ref{tab:same_input_layers} are attention-output or retrieved-content measurements, not raw retrieval matrices, and they are similar to the Transformer block-output baseline while giving a slightly larger positive average bridge in higher layers. The independently trained static-memory ViTH model separates into a positive retrieval-matrix bridge ($B_P=+0.130\pm0.071$) and a negative retrieved-content bridge ($B_C=-0.253\pm0.082$), showing that routing and content carry different signals. Sensorium V1 calcium has mean $\tau=0.2563$ seconds and CV $0.0593$. FORCE-visual has much longer effective persistence, with mean $\tau=3.6614$ image presentations and CV $0.2534$. Thus the same-input result does not support a single ``most biological'' model; it separates compact feedforward-like visual representations from slower recurrent reservoir dynamics, and the two-mode retrieval analysis keeps routing-matrix claims separate from retrieved-content or hidden-state claims.

\begin{table}[t]
\centering
\footnotesize
\caption{Per-layer same-input visual alignment. V1T and FORCE-visual timescales are in image presentations; Sensorium V1 is in seconds. ViTH values are means $\pm$ sample SD over three independently trained seeds.}
\label{tab:same_input_layers}
\resizebox{\linewidth}{!}{%
\begin{tabular}{llrrrrl}
\toprule
Model & Layer or representation & Units & Mean $\tau$ & CV $\tau$ & $\bridge$ & $\tau$ unit \\
\midrule
V1T-Transformer & layer0/block out & 155 & 0.5831 & 0.0812 & -0.0180 & image presentations \\
V1T-Transformer & layer1/block out & 155 & 0.5846 & 0.0729 & -0.0680 & image presentations \\
V1T-Transformer & layer2/block out & 155 & 0.5886 & 0.0684 & 0.0815 & image presentations \\
V1T-Transformer & layer3/block out & 155 & 0.5932 & 0.0769 & 0.0201 & image presentations \\
V1T-Hopfield & layer0/attention out & 155 & 0.5915 & 0.0936 & 0.0388 & image presentations \\
V1T-Hopfield & layer1/attention out & 155 & 0.5842 & 0.0679 & -0.0022 & image presentations \\
V1T-Hopfield & layer2/attention out & 155 & 0.5909 & 0.0767 & 0.0977 & image presentations \\
V1T-Hopfield & layer3/attention out & 155 & 0.6060 & 0.0865 & 0.1022 & image presentations \\
ViTH (trained, visual) & layer0/$\mathbf{M}$ ($B_P$) & 512 & $0.606\pm0.013$ & $0.091\pm0.009$ & $+0.130\pm0.071$ & image presentations \\
Sensorium V1 & calcium activity & 2000 & 0.2563 & 0.0593 & -- & seconds \\
FORCE-visual & reservoir & 500 & 3.6614 & 0.2534 & -0.0090 & image presentations \\
\bottomrule
\end{tabular}%
}
\end{table}

\FloatBarrier
\subsection{Standard brain-alignment metrics show modest representation alignment, not neural prediction}

\begin{figure}[t]
    \centering
    \includegraphics[width=0.98\linewidth]{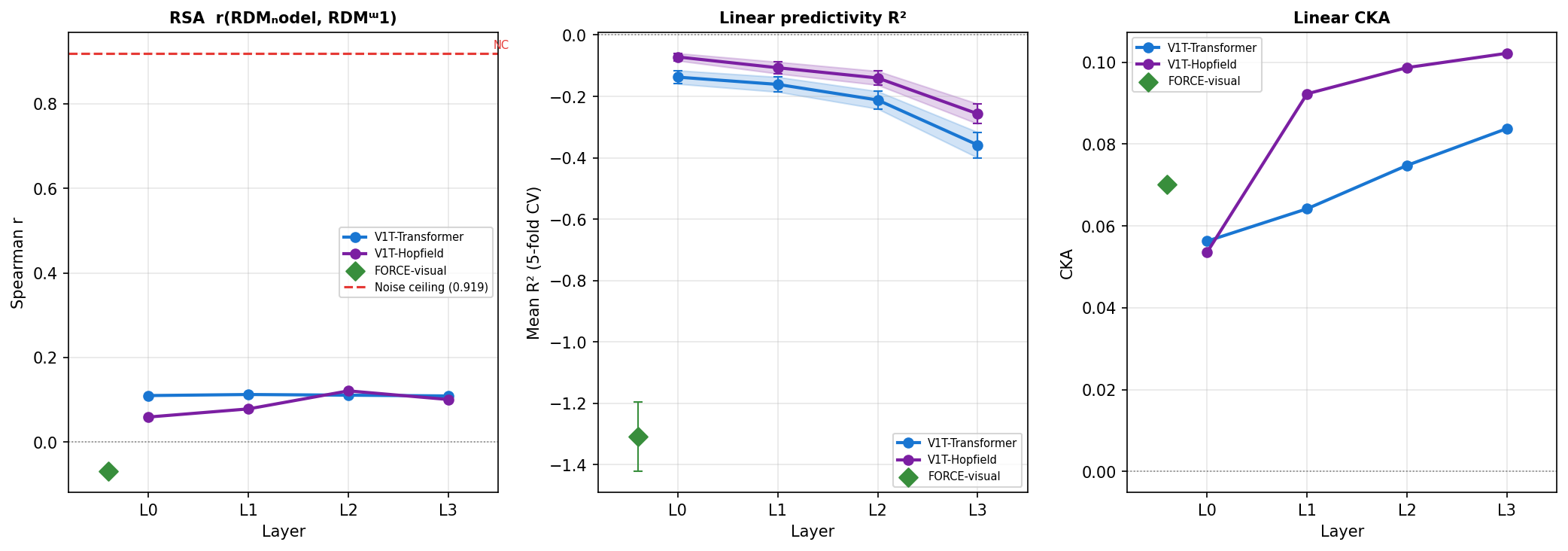}
    \caption{Same-input brain-alignment metrics on GrayImageNet images. The left plot reports RSA and shows the split-half RSA noise ceiling for Sensorium V1 responses as the dashed line. The middle plot reports cross-validated linear predictivity $R^2$ with $\pm$ SEM across five folds. The right plot reports linear CKA. The noise ceiling is an RSA-only reference and is not plotted for $R^2$ or CKA.}
    \label{fig:brain_alignment}
\end{figure}

Timescale alignment is not a substitute for standard neural-response alignment. We therefore also compute RSA, CKA, and cross-validated linear predictivity against Sensorium V1 on the same 500 GrayImageNet images. Figure~\ref{fig:brain_alignment} and Table~\ref{tab:brain_alignment} show the result. The visual Transformer has RSA around $0.11$ across layers and CKA increasing from $0.056$ to $0.084$. The Hopfield interpretation reaches the highest RSA in layer 2 ($0.121$) and the highest CKA in layer 3 ($0.102$). Relative to five random-initialization controls, the trained V1T-Transformer is $16.1$--$30.3$ control SDs higher for RSA and $30.1$--$46.3$ control SDs higher for CKA; the V1T-Hopfield interpretation is $7.0$--$63.6$ control SDs higher for RSA and $32.8$--$47.0$ control SDs higher for CKA. These large control-normalized gaps mean that the trained models are clearly separated from the random-initialization controls. Because the control scores vary little across five initializations, the values should not be read as formal significance tests or $p$ values. FORCE-visual has negative RSA ($-0.069$) but nonzero CKA ($0.070$), consistent with it occupying a slow recurrent regime rather than a representation aligned to V1 images. Cross-validated linear predictivity is negative in $R^2$ for all models under this simple readout, so we do not claim accurate neural-response prediction. Instead, the standard metrics show representation geometry above random-initialization controls while remaining far below the split-half RSA noise ceiling of $0.919$.

\begin{table}[t]
\centering
\footnotesize
\caption[Same-input visual brain-alignment metrics]{Same-input visual brain-alignment metrics. RSA is representational similarity analysis, CKA is centered kernel alignment, and $R^2$ is cross-validated linear predictivity. RSA $z_{\mathrm{ctrl}}$ and CKA $z_{\mathrm{ctrl}}$ are descriptive random-control $z$ scores relative to five random initializations; they are not parametric significance tests. Negative $R^2$ means that the linear readout generalizes worse than predicting the held-out mean response.}
\label{tab:brain_alignment}
\resizebox{\linewidth}{!}{%
\begin{tabular}{llrrrrrrrr}
\toprule
Model & Layer or representation & Features & RSA $r$ & RSA $z_{\mathrm{ctrl}}$ & CKA & CKA $z_{\mathrm{ctrl}}$ & Linear $R^2$ & Linear $r$ \\
\midrule
V1T-Transformer & layer0/block out & 155 & 0.1101 & 26.1 & 0.0563 & 30.1 & -0.1373 & 0.0835 \\
V1T-Transformer & layer1/block out & 155 & 0.1126 & 30.3 & 0.0642 & 39.2 & -0.1610 & 0.0957 \\
V1T-Transformer & layer2/block out & 155 & 0.1110 & 16.1 & 0.0748 & 46.3 & -0.2118 & 0.1110 \\
V1T-Transformer & layer3/block out & 155 & 0.1092 & 19.7 & 0.0838 & 45.4 & -0.3581 & 0.1286 \\
V1T-Hopfield & layer0/attention out & 155 & 0.0594 & 7.0 & 0.0536 & 45.4 & -0.0716 & 0.0509 \\
V1T-Hopfield & layer1/attention out & 155 & 0.0786 & 14.2 & 0.0923 & 34.8 & -0.1067 & 0.0857 \\
V1T-Hopfield & layer2/attention out & 155 & 0.1212 & 43.8 & 0.0987 & 47.0 & -0.1401 & 0.1070 \\
V1T-Hopfield & layer3/attention out & 155 & 0.1008 & 63.6 & 0.1022 & 32.8 & -0.2566 & 0.1361 \\
FORCE-visual & reservoir & 500 & -0.0692 & -- & 0.0702 & -- & -1.3091 & 0.0812 \\
\bottomrule
\end{tabular}%
}
\end{table}

\FloatBarrier
\subsection{Functional biological references provide distinct anchors}

\begin{figure}[!htbp]
    \centering
    \includegraphics[width=0.90\linewidth]{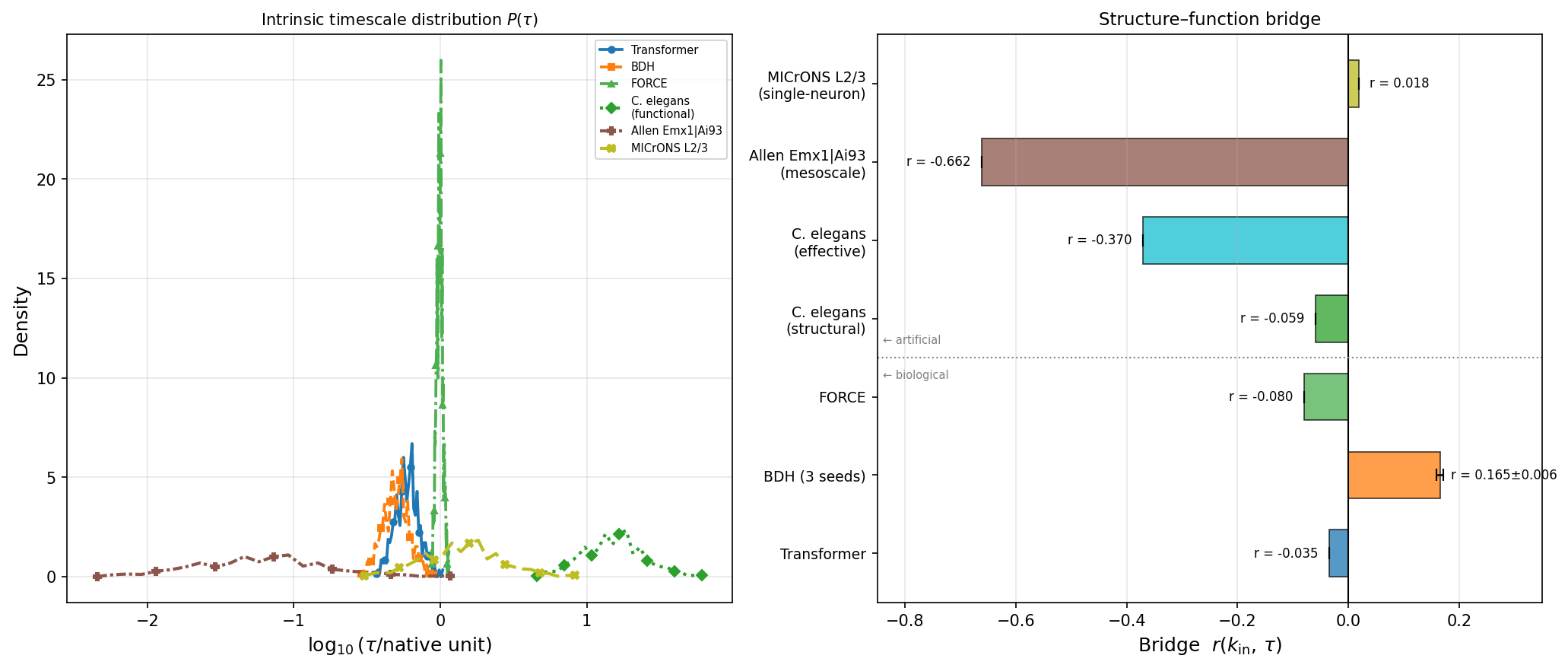}
    \caption{Biological and artificial functional references. The left plot shows intrinsic-timescale distributions on a log native-unit scale; tokens and seconds are not numerically interchangeable. The right plot shows structure--function bridge values, with biological references above the separator and artificial models below it. The BDH bridge bar shows mean $\pm$ sample SD across three seeds.}
    \label{fig:functional_bio}
\end{figure}

Figure~\ref{fig:functional_bio} summarizes biological and artificial functional references. C. elegans functional analysis uses calcium timescales and an effective GC graph. Allen visual-cortex two-photon activity has short mean $\tau$ and large heterogeneity. MICrONS fluorescence has longer mean $\tau$ and a near-zero bridge. They define a range of functional regimes that an ANN may match or fail to match.

\FloatBarrier
\subsection{Graph robustness: thresholding does not erase the anatomical gap}

\begin{figure}[H]
    \centering
    \includegraphics[width=0.80\linewidth]{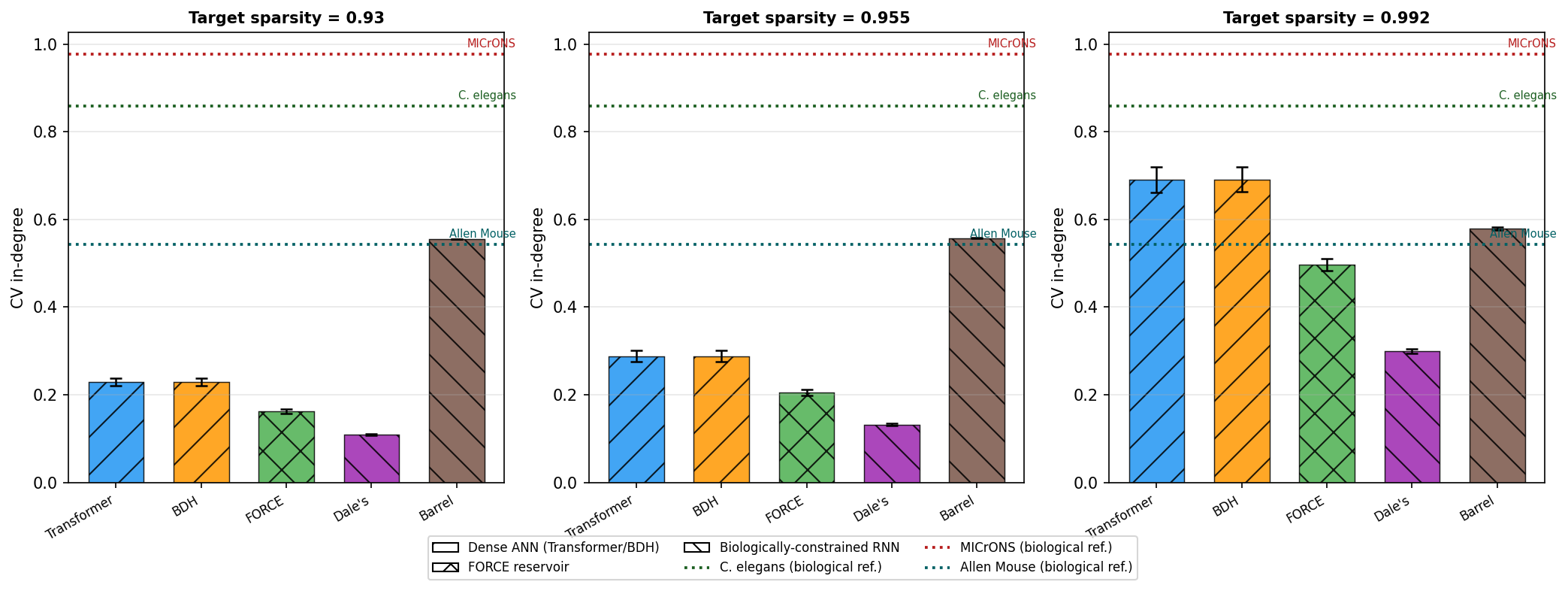}
    \caption{Robustness under sparsity matching. Bars show in-degree CV after thresholding artificial and recurrent matrices to target sparsity levels. Horizontal reference lines mark biological CV values, with labels shown in each plot. Hatching distinguishes dense ANN, FORCE-reservoir, and biologically constrained recurrent-network groups.}
    \label{fig:sparsity_matched}
\end{figure}

Because dense ANN matrices have exact-zero sparsity near zero, a natural objection is that small weights should be thresholded. Figure~\ref{fig:sparsity_matched} and Table~\ref{tab:sparsity_matched} answer this by matching sparsity levels. At target sparsity $0.955$, Transformer reaches in-degree CV $0.672$, BDH reaches $0.342$, FORCE reaches $0.204$, Dale's-law RNN reaches $0.136$, and barrel-cortex RNN reaches $0.558$. At target sparsity $0.992$, Transformer and BDH become more heterogeneous, but this heterogeneity is created by a magnitude threshold rather than by an explicitly sparse architecture. Thus thresholding can manufacture sparse graphs, but the result is a threshold-dependent graph, not the anatomical graph implied by the original dense parameterization.

\begin{table}[!htbp]
\centering
\scriptsize
\setlength{\tabcolsep}{4pt}
\caption{Selected sparsity-matched robustness values. The target sparsity is imposed by thresholding or by existing graph density.}
\label{tab:sparsity_matched}
\resizebox{\linewidth}{!}{%
\begin{tabular}{llrrrr}
\toprule
System & Setting & Sparsity & Mean in-degree & CV in-degree & Reciprocity \\
\midrule
Transformer & exact zero & 0.0000 & 256.00 & 0.000 & 0.0018 \\
Transformer & matched 0.955 & 0.9550 & 11.52 & 0.672 & -0.0002 \\
Transformer & matched 0.992 & 0.9920 & 2.04 & 1.038 & 0.0000 \\
BDH & exact zero & 0.0000 & 256.00 & 0.000 & 0.0031 \\
BDH & matched 0.955 & 0.9550 & 11.52 & 0.342 & -0.0020 \\
BDH & matched 0.992 & 0.9920 & 2.05 & 0.855 & 0.0000 \\
FORCE & exact zero & 0.0020 & 499.00 & 0.000 & -0.0010 \\
FORCE & matched 0.955 & 0.9550 & 22.50 & 0.204 & 0.0007 \\
Dale's-law RNN & exact zero & 0.8502 & 215.72 & 0.0818 & 0.0494 \\
Barrel-cortex RNN & exact zero & 0.9301 & 294.75 & 0.5554 & -0.0337 \\
C. elegans reference & exact zero & 0.9550 & 13.50 & 0.8593 & 0.1398 \\
MICrONS reference & exact zero & 0.9917 & 3.81 & 0.9772 & 0.0082 \\
Allen Mouse reference & exact zero & 0.9118 & 27.86 & 0.5432 & 0.2231 \\
\bottomrule
\end{tabular}%
}
\end{table}

\FloatBarrier
\subsection{Null-model statistics separate robust and fragile bridge claims}

\begin{figure}[H]
    \centering
    \begin{subfigure}[t]{0.49\linewidth}
        \centering
        \includegraphics[width=\linewidth]{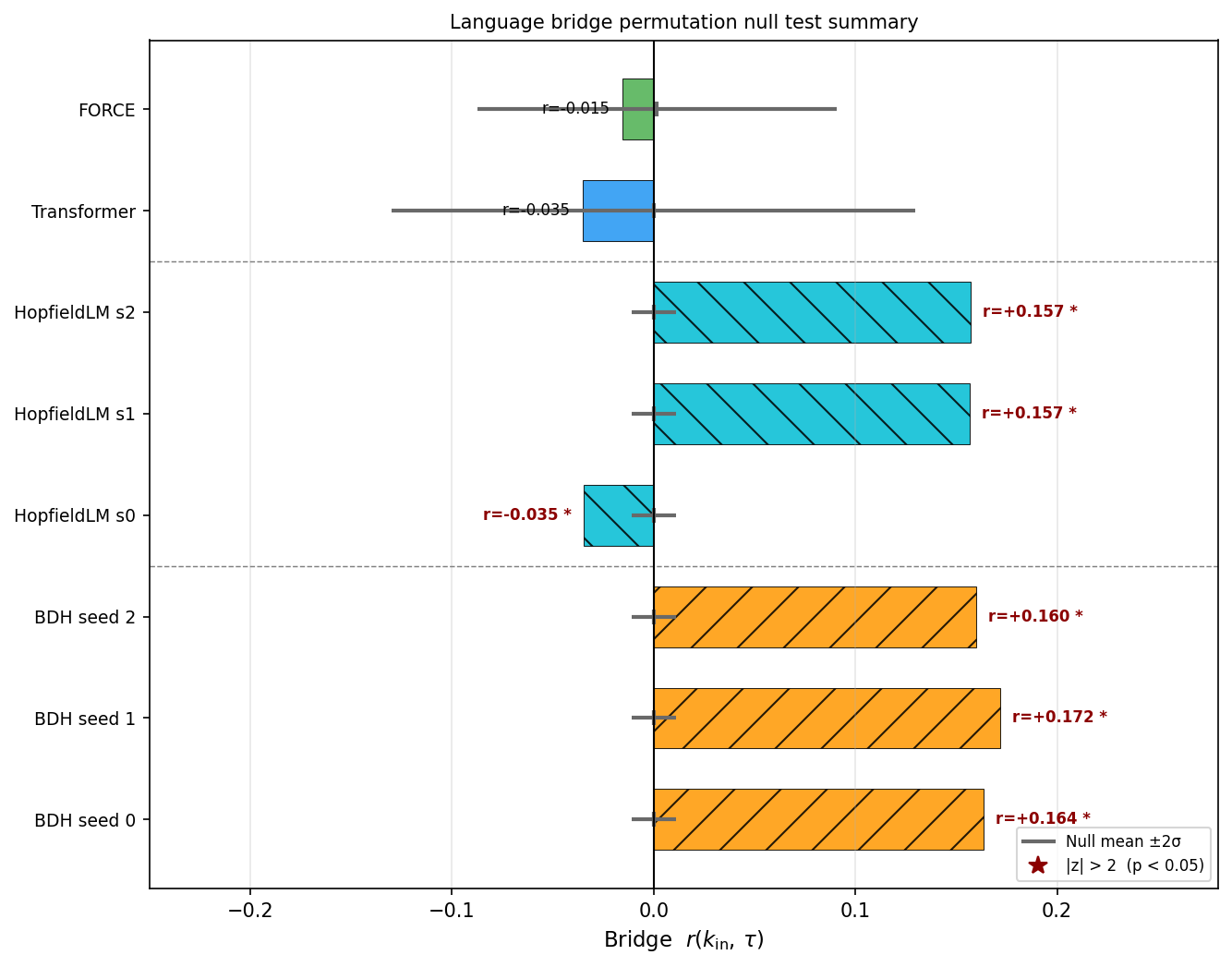}
        \caption{Language models.}
        \label{fig:bridge_perm_language}
    \end{subfigure}
    \hfill
    \begin{subfigure}[t]{0.49\linewidth}
        \centering
        \includegraphics[width=\linewidth]{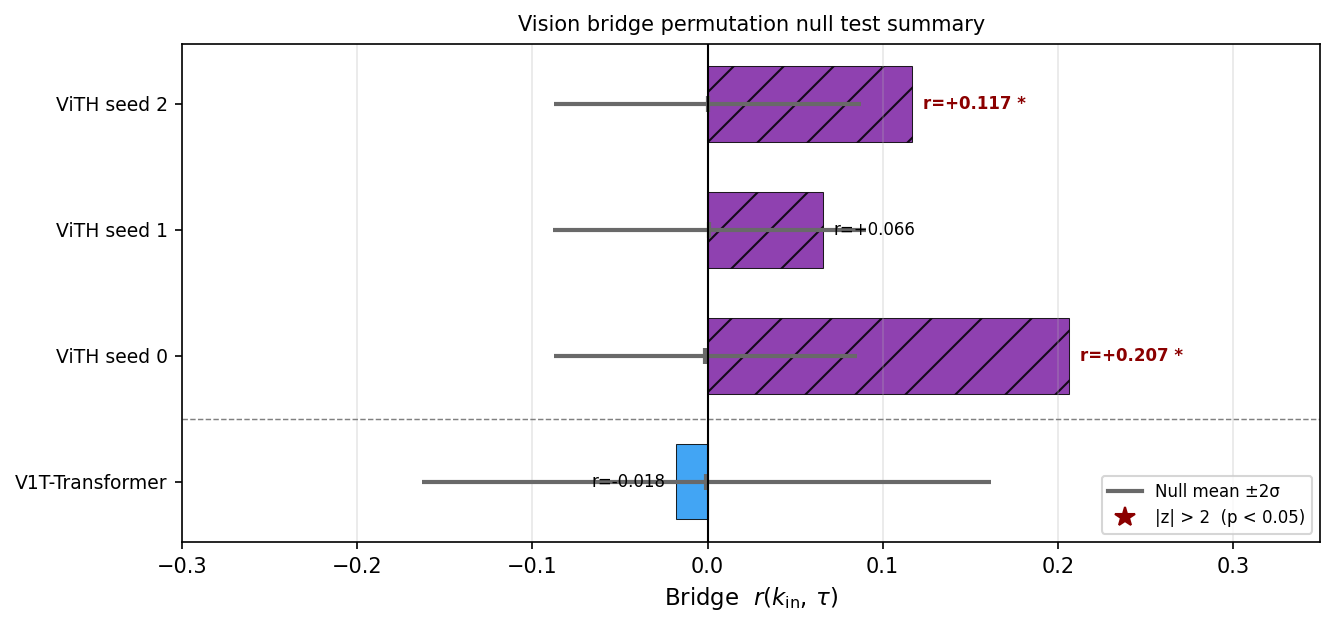}
        \caption{Visual models.}
        \label{fig:bridge_perm_vision}
    \end{subfigure}
    \caption{Permutation controls for the in-degree--timescale bridge statistic. Bars show observed bridge estimates and gray intervals show the empirical null mean $\pm 2\sigma$ from 1000 in-degree label permutations; asterisks mark $|z|>2$. BDH is consistently positive across seeds, HopfieldLM is seed-variable, the language Transformer and TinyShakespeare-driven FORCE remain close to the null, and ViTH routing bridges are positive across seeds. Retrieved-content bridge values are summarized separately in Table~\ref{tab:two_modes}.}
    \label{fig:bridge_perm_summary}
\end{figure}

The bridge statistic can appear nonzero by chance, especially when the number of units is small or when degree values have limited variation. We therefore use a permutation null that shuffles the association between $\indeg_i$ and $\tau_i$. The reported $z$ values measure distance from this empirical null, and the $p$ values are permutation-tail probabilities. Figure~\ref{fig:bridge_perm_summary} and Table~\ref{tab:nulls} show the result.

BDH has a consistent positive bridge across language seeds ($r=0.1598$--$0.1717$) with very large permutation-null $z$ scores. The language Transformer and the TinyShakespeare-driven FORCE reservoir remain near the null, with FORCE giving $r=-0.0155$, $z=-0.39$, and $p=0.662$. The V1T-Transformer hidden-state baseline also remains near the null ($r=-0.0180$, $z=-0.21$, $p=0.826$). Thus, the strongest robust positive bridge in this null test is BDH, whereas the dense Transformer, V1T hidden-state baseline, and FORCE text reservoir do not show comparable evidence.

For Hopfield systems, the routing-level nulls are informative but not a complete Hopfield verdict. HopfieldLM is seed-variable in the routing summary ($B_P=-0.0345$ to $0.1573$), while ViTH routing bridges are positive across seeds ($B_P=0.0661$ to $0.2067$). The retrieved-content counterpart is a different measured object, so it is reported separately in Section~\ref{sec:two_mode_results} and Table~\ref{tab:two_modes}. These observations motivate the two-mode retrieval analysis below: the sign and stability of a bridge depend on whether routing, retrieved content, or a hidden state is measured.

\begin{table}[H]
\centering
\footnotesize
\caption{Permutation null test for the bridge metric $\bridge=\mathrm{corr}(k_{\mathrm{in}},\tau)$.
The null distribution is obtained by shuffling $k_{\mathrm{in}}$ labels 1000 times per model.
BDH is consistently positive across seeds. Static-memory Hopfield architectures form bridges
in some seeds but show larger seed variability. V1T-Transformer and TinyShakespeare-driven FORCE
remain near the null.}
\label{tab:nulls}
\resizebox{\linewidth}{!}{%
\begin{tabular}{lrrrrr}
\toprule
System & $\hat{r}$ & Null mean & Null SD & $z$ & $p$ \\
\midrule
BDH seed 0 & 0.1635 & 0.0001 & 0.0055 & 29.70 & $<0.001$ \\
BDH seed 1 & 0.1717 & 0.0001 & 0.0055 & 31.19 & $<0.001$ \\
BDH seed 2 & 0.1598 & 0.0001 & 0.0055 & 29.05 & $<0.001$ \\
\midrule
HopfieldLM seed 0 & $-0.0345$ & 0.0001 & 0.0055 & $-6.46$ & $<0.001$ \\
HopfieldLM seed 1 & 0.1565 & 0.0001 & 0.0055 & 28.44 & $<0.001$ \\
HopfieldLM seed 2 & 0.1573 & 0.0001 & 0.0055 & 28.58 & $<0.001$ \\
\midrule
V1T-Transformer & $-0.0180$ & $-0.0006$ & 0.0813 & $-0.21$ & 0.826 \\
ViTH seed 0 & 0.2067 & $-0.0013$ & 0.0432 & 4.81 & $<0.001$ \\
ViTH seed 1 & 0.0661 & 0.0010 & 0.0447 & 1.46 & 0.138 \\
ViTH seed 2 & 0.1168 & $-0.0000$ & 0.0439 & 2.66 & 0.008 \\
\midrule
Transformer (language) & $-0.0352$ & $-0.0001$ & 0.0649 & $-0.54$ & 0.579 \\
FORCE (TinyShakespeare) & $-0.0155$ & 0.0017 & 0.0446 & $-0.39$ & 0.662 \\
\bottomrule
\end{tabular}%
}
\end{table}

\FloatBarrier
\subsection{Two-mode Hopfield retrieval case study separates routing and retrieved content}
\label{sec:two_mode_results}

\begin{figure}[H]
\centering
\includegraphics[width=0.82\linewidth]{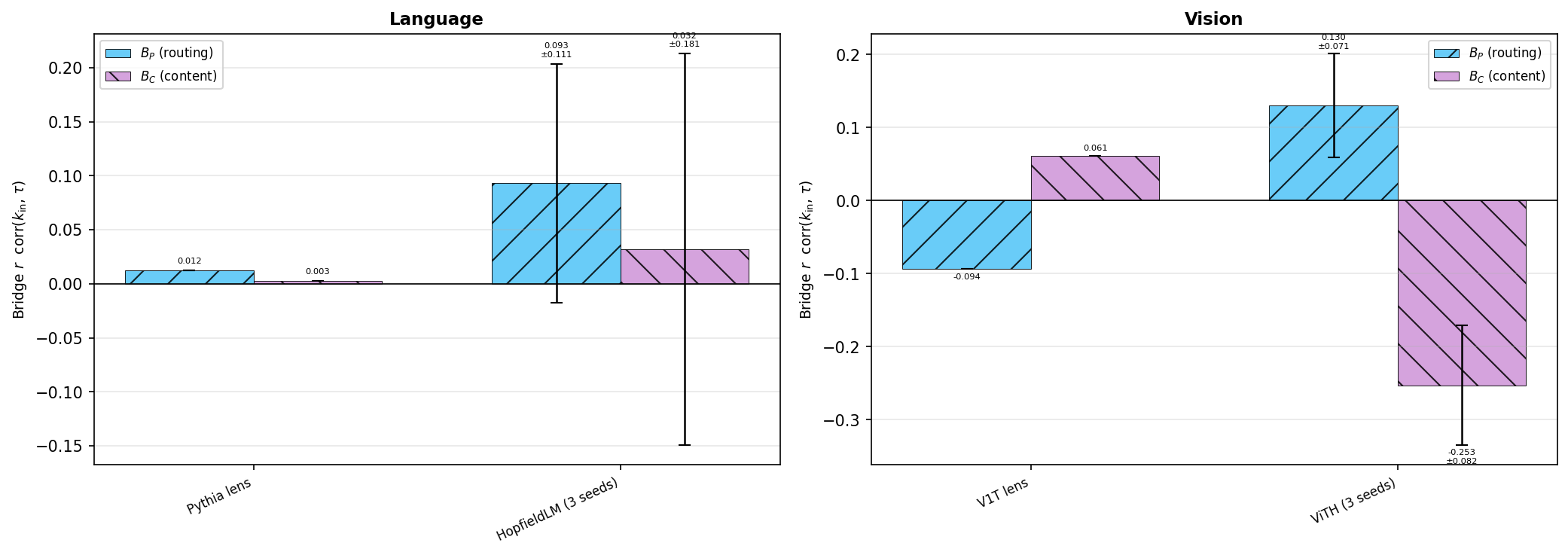}
\caption{Two-mode bridge profile. Same-parameter retrieval lenses are single-value measurements and remain near null or weak under both modes. Error bars show sample SD across three independently trained seeds for HopfieldLM and ViTH. HopfieldLM is seed-variable, while ViTH shows a consistent routing--content split: positive routing bridge $B_P$ and negative content bridge $B_C$. Colors encode Hopfield measured object (blue/cyan for the retrieval-matrix routing bridge $B_P$, magenta/purple for the retrieved-content bridge $B_C$), not model identity.}
\label{fig:two_modes_bar}
\end{figure}

For this reason, we report a separate two-mode Hopfield summary rather than a single Hopfield bridge score. For every Hopfield-related system, we compute the same bridge statistic twice: $B_P$ on the retrieval matrix and $B_C$ on the retrieved content. The two modes use the same ordered stimulus axis and the same bridge formula, but they use mode-appropriate structural weights for in-degree: key or memory-address weights for $B_P$, and value or memory-content weights for $B_C$. The resulting summary is reported in Table~\ref{tab:two_modes} and Figure~\ref{fig:two_modes_bar}.

\begin{table}[H]
\centering
\footnotesize
\caption{Two-mode bridge scores.
$B_P$ = bridge metric on retrieval-matrix lens;
$B_C$ = bridge metric on retrieved-content lens;
$\Delta B = B_C - B_P$.
Same-checkpoint lens models (Pythia-31m, V1T) are single values.
HopfieldLM and ViTH show mean $\pm$ sample SD over 3 independently trained seeds (ddof\,=\,1).}
\label{tab:two_modes}
\begin{tabular}{lrrr}
\toprule
System & $B_P$ & $B_C$ & $\Delta B$ \\
\midrule
    Pythia-31m lens (language) & $+0.012$ & $+0.003$ & $-0.009$ \\
    HopfieldLM (trained, language, 3 seeds) & $+0.093 \pm 0.111$ & $+0.032 \pm 0.181$ & $-0.061 \pm 0.264$ \\
    V1T lens (vision) & $-0.094$ & $+0.061$ & $+0.155$ \\
    ViTH (trained, vision, 3 seeds) & $+0.130 \pm 0.071$ & $-0.253 \pm 0.082$ & $-0.383 \pm 0.099$ \\
\bottomrule
\end{tabular}
\end{table}

Table~\ref{tab:two_modes} makes the measured-object dependence explicit. The same-parameter interpretation rows confirm that the Transformer-equivalent Hopfield interpretation is a measurement view of an existing model, not an independent architecture. Pythia-31m gives near-null values in language ($B_P=+0.012$, $B_C=+0.003$), and V1T gives weak, mode-dependent values in vision ($B_P=-0.094$, $B_C=+0.061$).

For independently trained static-memory Hopfield models, the two axes reveal architecture-specific behavior. HopfieldLM is highly seed-variable ($B_P=+0.093\pm0.111$, $B_C=+0.032\pm0.181$), and the sign of $\Delta B$ is inconsistent across seeds. ViTH is qualitatively different: $B_P$ is positive across all seeds ($+0.130\pm0.071$), whereas $B_C$ is consistently negative ($-0.253\pm0.082$). Thus ViTH exhibits a routing--content split: memory slots that are retrieved stably are not the same object as the content dimensions that carry slow variation.

Combined with the near-null V1T hidden-state baseline in Figure~\ref{fig:bridge_perm_summary} and Table~\ref{tab:nulls}, these results show that the bridge statistic should not be read as a single Hopfield or biological-plausibility score. Each bridge must be interpreted after specifying the measured object, sign, seed stability, and control. Averaging routing and content into one Hopfield score would hide the main empirical result.

\FloatBarrier
\subsection{Learning and input controls identify learned, input-conditioned effects}

\begin{figure}[t]
    \centering
    \begin{subfigure}{0.45\linewidth}
        \centering
        \includegraphics[width=\linewidth]{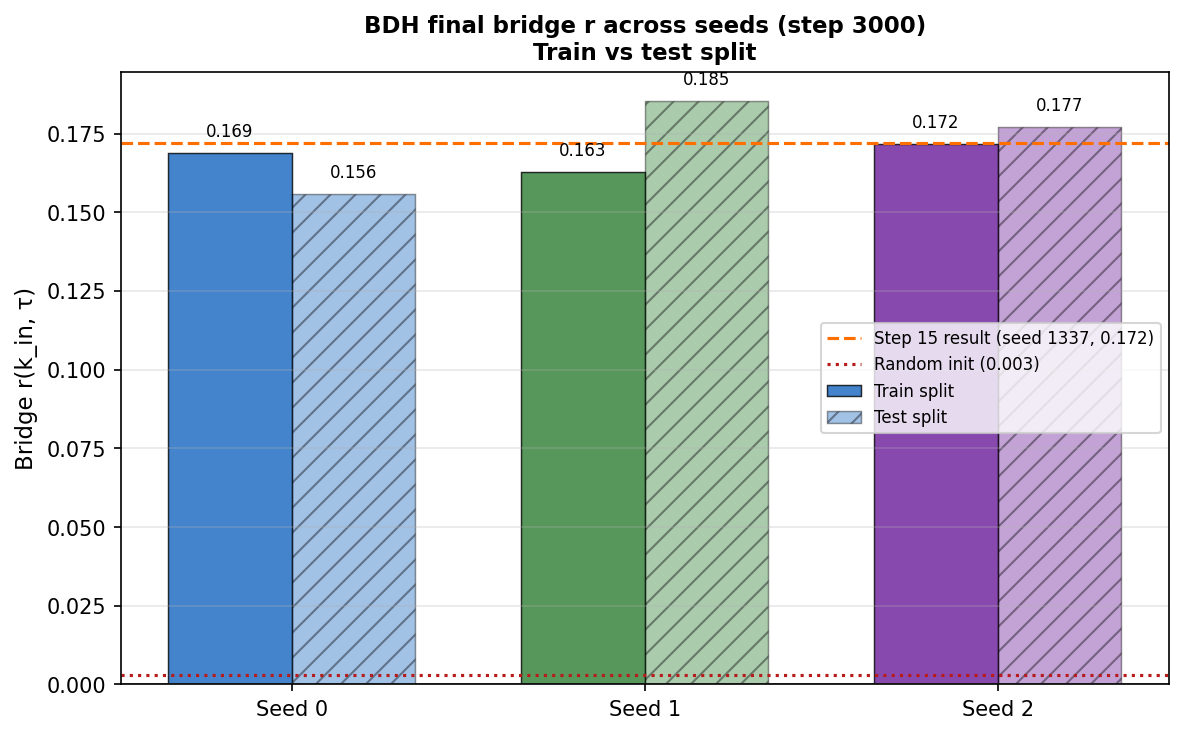}
        \caption{Final bridge across seeds.}
    \end{subfigure}\hfill
    \begin{subfigure}{0.45\linewidth}
        \centering
        \includegraphics[width=\linewidth]{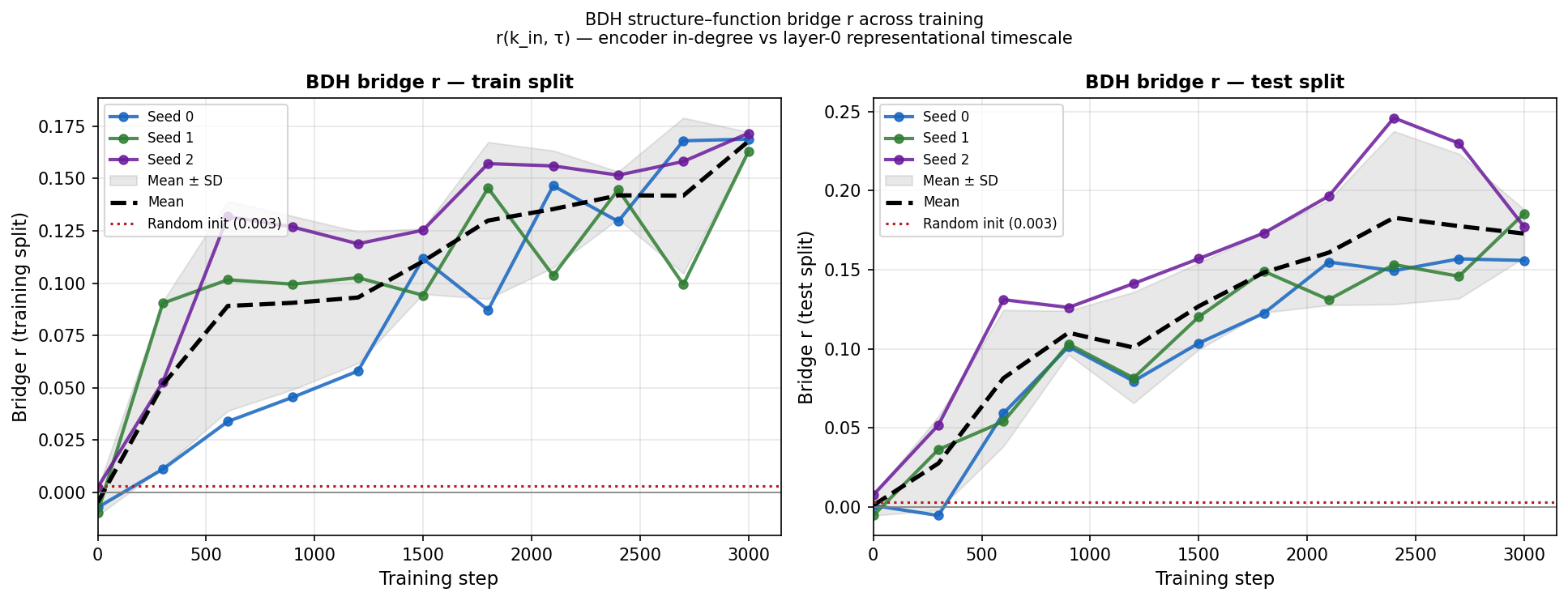}
        \caption{Bridge across training.}
    \end{subfigure}
    \caption{BDH bridge robustness. The bridge is close to zero at initialization, grows with training, appears in both training and held-out splits, and is stable across three seeds. Colors distinguish random seeds; hatching distinguishes training and held-out splits.}
    \label{fig:bdh_controls}
\end{figure}

Two additional controls clarify whether the strongest positive results are architectural artifacts. First, the BDH language bridge is stable across seeds and grows during training. Across three seeds at training step 3000, the bridge is $0.168\pm0.005$ on the training split and $0.173\pm0.015$ on the held-out split, while the initialization mean is near zero ($-0.0048$ on the training split and $0.0011$ on the held-out split). Figure~\ref{fig:bdh_controls} shows both the final-seed comparison and the training trajectory. This supports the narrower claim that a nonrandom functional structure--function association is learned; it does not make the dense BDH parameter matrix an anatomical connectome.

\begin{figure}[t]
    \centering
    \includegraphics[width=0.72\linewidth]{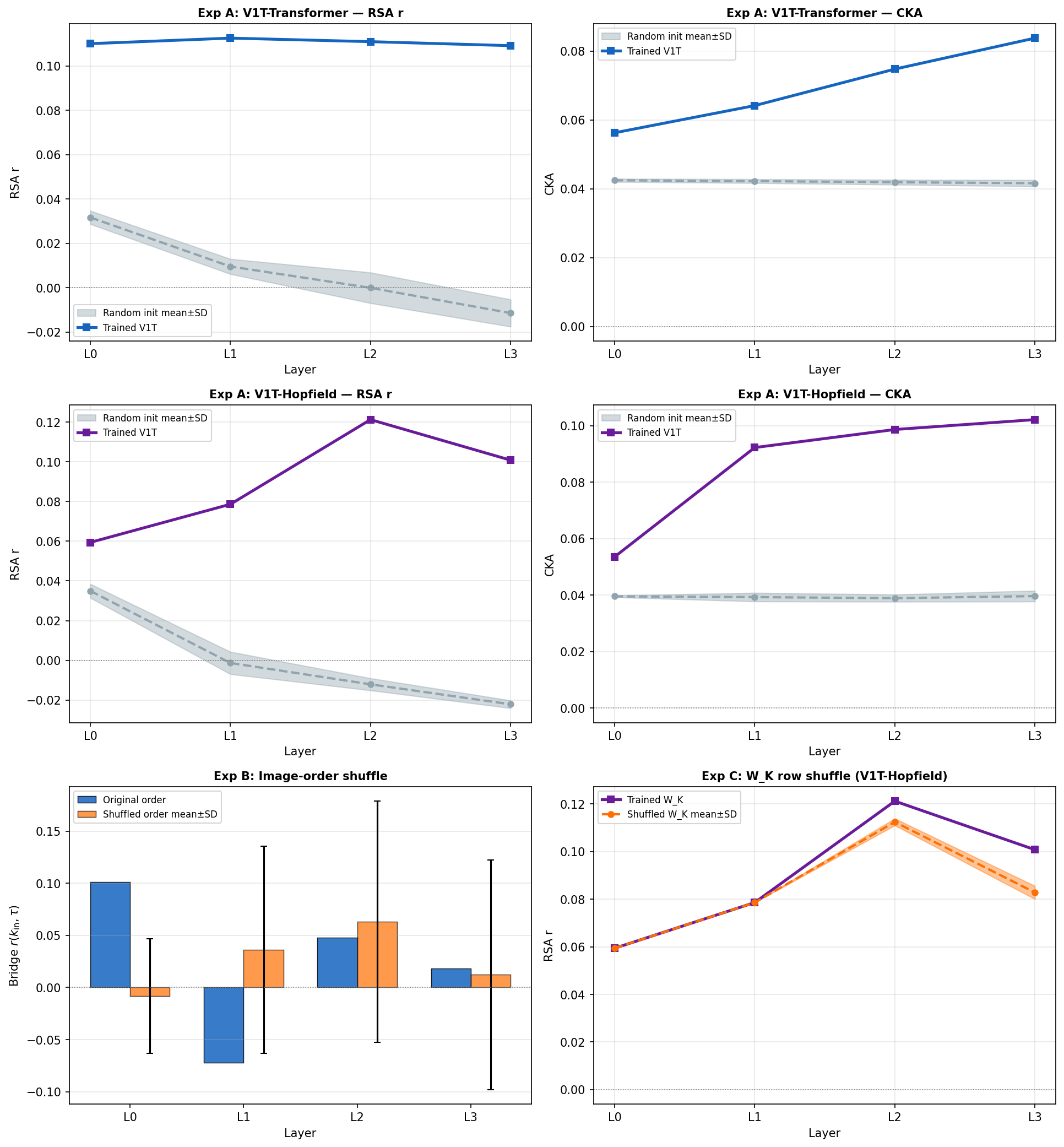}
    \caption{V1T controls. The top and middle rows compare trained V1T and V1T-Hopfield representations with random-initialization controls for RSA and CKA. The lower-left plot tests image-order shuffling on bridge estimates. The lower-right plot tests Hopfield key-projection row shuffling for RSA. Shaded bands or error bars show available mean $\pm$ SD intervals.}
    \label{fig:v1t_controls}
\end{figure}

Second, the same-input visual results are partly learned and partly sequence-sensitive. The independently trained ViTH rows complement the V1T-Hopfield interpretation by testing a Hopfield architecture with its own learned static memory bank. In Figure~\ref{fig:v1t_controls}, trained V1T-Transformer and V1T-Hopfield RSA and CKA are consistently above random-initialization controls. However, shuffling image order reduces intrinsic timescales from roughly $0.58$--$0.61$ image presentations to roughly $0.49$--$0.50$ image presentations, and bridge values fluctuate around zero. Shuffling rows of the Hopfield key projection leaves lower-layer RSA unchanged in this instantiation but reduces the higher-layer Hopfield RSA and CKA, especially in layer 3. Thus the visual same-input effects should be interpreted as learned and input-conditioned rather than as evidence about fixed anatomy.

\begin{table}[H]
\centering
\footnotesize
\caption{Selected learning and input controls. Values are means across seeds where applicable. Random means are across five random initializations or shuffles. Control $z$ is $(s_{\mathrm{trained}}-\mu_{\mathrm{control}})/\sigma_{\mathrm{control}}$ when the control standard deviation is available.}
\label{tab:learning_controls}
\resizebox{\linewidth}{!}{%
\begin{tabular}{llrrrr}
\toprule
Control & Model/layer & Trained or original & Control mean & Control SD & Control $z$ \\
\midrule
BDH seeds & final train bridge & $0.168\pm0.005$ & -0.0048 & -- & -- \\
BDH seeds & final held-out bridge & $0.173\pm0.015$ & 0.0011 & -- & -- \\
Random initialization & V1T-Transformer L3 RSA & 0.1092 & -0.0114 & 0.0061 & 19.8 \\
Random initialization & V1T-Hopfield L3 RSA & 0.1008 & -0.0221 & 0.0019 & 64.7 \\
Random initialization & V1T-Transformer L3 CKA & 0.0838 & 0.0417 & 0.0009 & 46.8 \\
Random initialization & V1T-Hopfield L3 CKA & 0.1022 & 0.0397 & 0.0019 & 32.9 \\
Image-order shuffle & Transformer L3 mean $\tau$ & 0.5932 & 0.4944 & 0.0078 & 12.7 \\
Image-order shuffle & Hopfield L3 mean $\tau$ & 0.6060 & 0.4941 & 0.0049 & 22.8 \\
Hopfield key shuffle & Hopfield L3 RSA & 0.1008 & 0.0828 & 0.0028 & 6.4 \\
Hopfield key shuffle & Hopfield L3 CKA & 0.1022 & 0.0845 & 0.0005 & 35.4 \\
\bottomrule
\end{tabular}%
}
\end{table}

\FloatBarrier

\section{Discussion}
\label{sec:discussion}

The central message is that biological plausibility claims should be reported as an audit profile. A phrase such as ``brain-like'' bundles anatomical wiring, input-conditioned functional organization, neural-response prediction, learning-rule assumptions, and structure--function coupling. Table~\ref{tab:audit_verdicts} makes these verdicts explicit. Our experiments show that the dimensions separate cleanly: dense ANN weights fail exact-zero anatomy, visual Transformer representations can still align above random with V1 response geometry, simple linear V1 prediction remains weak, independently trained static-memory Hopfield architectures show mode-dependent bridge formation, and BDH develops a learned functional bridge despite dense structural matrices.

\paragraph{Guidance for model assessment.} A biologically motivated model should be assessed by first naming the claim family and measured object, then interpreting the result only under the corresponding metric, reference class, and control. This makes the admissible statement local: model X is closer to reference Y under metric M, object O, and control C. The same model may therefore be anatomically contradicted, representationally supported, and learning-rule out of scope. Negative outcomes such as exact-zero density, negative $R^2$, or negative bridge sign are part of the assessment because they identify which biological analogy failed rather than forcing a global verdict.

\paragraph{Metric-local plausibility statements are meaningful.} The audit framework avoids a global model ranking, yet it enables direct comparisons under a specified metric. With exact-zero sparsity as the claim, the barrel-cortex-inspired and Dale's-law recurrent networks are more anatomically plausible than dense Transformer, same-parameter Hopfield interpretation, HopfieldLM, ViTH, or BDH parameter matrices. With same-input RSA and CKA as the claim, trained V1T-Transformer and V1T-Hopfield representations align more strongly with Sensorium V1 than random-initialization controls. With cross-validated linear neural prediction as the claim, the current visual features provide weak evidence because mean $R^2$ is negative. With the in-degree--timescale bridge as the claim, trained BDH gives the strongest and most seed-stable positive artificial result. HopfieldLM shows seed-variable routing and content bridges, whereas ViTH shows a stable split between positive routing bridge and negative content bridge; neither matches BDH's seed-stable positive bridge under the present protocols. The biological references show that negative and near-zero bridges also occur.

\paragraph{Transformer-equivalent Hopfield interpretations and trained Hopfield architectures answer different questions.} The Transformer-equivalent Hopfield interpretation isolates retrieval objects from a fixed parameter setting; it is a functional readout of the same anatomical parameter graph, not a separate model. In that interpretation, the retrieval matrix $\mat{R}$ measures routing or memory selection, while the retrieved content $\mat{C}=\mat{R}\mat{V}$ measures the content returned by that routing. HopfieldLM and ViTH provide architecture-level comparisons because their learned static memory banks are trained independently and expose the parallel objects $\mat{R}_{M}$ and $\mat{C}_{M}$. HopfieldLM is seed-variable under both modes, whereas ViTH shows a consistent split with positive routing bridge and negative content bridge. These results indicate that static memory can support structure--function coupling, but the sign and stability depend on whether routing or retrieved content is measured.

\paragraph{Negative biological bridges are interpretable outcomes.} A positive in-degree--timescale bridge is a mechanistic hypothesis inspired by recurrent integration and topology-timescale theory, with circuit-dependent sign. In C.~elegans and the Allen-style functional reference, high structural or effective input can be associated with shorter timescales. One plausible scenario is a division between fast sensorimotor hubs and slow higher-order recurrent hubs. High-input sensory or motor nodes can act as rapidly driven relays, while high-input association nodes can integrate over longer temporal windows. The scalar in-degree used here also discards sign, cell type, synapse class, dendritic location, neuromodulation, and unobserved inputs. Effective Granger-causality in-degree adds another layer: it measures predictive drive in a recorded state, which can be high for fast follower units. Thus a negative biological bridge supplies a useful constraint on theory and a valid assay outcome.

\paragraph{Negative linear predictivity separates representation geometry from neuron-wise encoding.} The negative $R^2$ result clarifies the boundary of the same-input visual assay: trained V1T and V1T-Hopfield representations show population-level similarity to Sensorium V1 by RSA and CKA, but they do not provide an accurate held-out linear encoding model for individual V1 neurons. This distinction arises because the metrics ask different questions. RSA and CKA evaluate the geometry of image responses at the population level. $R^2$ evaluates calibrated prediction of individual V1 responses on held-out images. Negative $R^2$ means the learned linear mapping performs worse than the held-out mean-response baseline. Mechanisms include loss of retinotopic information through pooling, neuron-specific receptive-field mismatch, response variance dominated by state or noise, finite sample size relative to feature and neuron dimensionality, and suboptimal calibration by a simple linear readout. Thus, the appropriate positive claim is limited to population-level image-similarity structure above random-initialization controls; the stronger claim that these features predict held-out responses of individual V1 neurons is not supported by the current linear readout.

\paragraph{Functional routing, retrieved content, and anatomy remain separate evidence types.} Attention, same-parameter Hopfield interpretations, independently trained static-memory retrieval, sparse activation, Jacobians, Granger-causality graphs, and recurrent trajectories can all produce structured functional graphs. The retrieval matrix and retrieved content also answer different functional questions: where information is selected from versus what content is carried forward. Exact-zero parameter support asks a different anatomical question. This distinction reserves anatomical credit for fixed support and functional credit for measured routing, content, and dynamics.

\paragraph{Interventions should be part of the assay.} The image-order shuffle, Hopfield key-shuffle, trained-versus-random visual controls, and BDH training trajectory show why biological-plausibility claims need targeted controls. A descriptive statistic can reflect initialization, ordering, thresholding, or representation dimension. Stronger evidence comes from effects that survive or change predictably under an intervention: BDH's bridge grows during training and survives held-out and permutation controls; V1T representation geometry exceeds random-initialization controls; Hopfield key shuffles probe whether the same-parameter Hopfield interpretation carries the alignment.

\paragraph{Why no composite score?} Composite scores are useful when components measure a common construct. The components here measure different constructs: exact-zero anatomical sparsity, same-input representation geometry, linear neural predictivity, thresholded graph robustness, and bridge permutation statistics. Collapsing them would hide whether evidence comes from wiring, activity, stimulus alignment, or learned structure--function coupling. The audit profile preserves that information.

\section{Limitations}
\label{sec:limitations}

The assay is a measurement framework for selected biological-plausibility claims, not a complete theory of biological intelligence. Its main limitations are construct, data, and metric limitations.

\paragraph{Construct limits.} Node definitions differ across systems: a biological neuron, residual channel, sparse latent unit, memory slot, and reservoir unit are related measurement units rather than identical objects. Exact-zero structural sparsity is deliberately conservative for dense ANNs. It distinguishes anatomical support from post hoc pruning, while small-weight organization may still matter functionally.

\paragraph{Dataset and modality limits.} The Sensorium same-input analysis aligns visual stimuli while keeping physical units labeled: image presentations, seconds, and token positions have different interpretations. C.~elegans, Allen, and MICrONS functional references use different measurement modalities and act as reference anchors, not a single target distribution. We also do not cover invasive human recordings, behavioral alignment, decoding, animal intervention experiments, developmental data, or multimodal naturalistic movie and language settings except where they are needed to interpret the current metrics.

\paragraph{Metric limits.} The visual brain-alignment metrics are simple. RSA and CKA measure population geometry; cross-validated linear predictivity is negative in this setup and bounds the neural-encoding interpretation. The in-degree--timescale bridge is correlational and can have different signs in different circuits. The same-parameter Hopfield interpretation in the Transformer-equivalent setting shares the Transformer's learned structural matrices and contributes functional retrieval measurements rather than an independent anatomical graph. The two-mode analysis separates routing from retrieved content, but token-to-token, patch-to-patch, token-to-memory, and patch-to-memory tensors are still not identical objects. The independently trained HopfieldLM and ViTH rows address architecture-level comparison only at the reported scale and training regimes; their seed variability and mode dependence should be interpreted as part of the result rather than averaged away.

\paragraph{Out-of-scope claims.} The training-trajectory and random-initialization analyses show whether an observed bridge or alignment score is learned under the present optimization setup. They do not audit whether the optimizer, credit-assignment mechanism, local update rule, or developmental process is biologically plausible. Likewise, the paper does not test whether audit profiles improve downstream accuracy, robustness, latency, memory use, or model selection. Those are important future engineering and learning-rule claims, but they require separate measured objects, metrics, and controls.

\section{Conclusion}

We introduced a claim-specific structural--functional connectomic audit protocol for empirical biological plausibility. The assay separates architectural wiring, input-independent structural graphs, activity-derived functional or effective graphs, same-input neural alignment, and null-tested bridge statistics. Across Transformer, modern Hopfield, BDH, FORCE, topology-constrained RNNs, and biological references, the main result is a decomposition of claims. Dense ANN weights fail exact-zero anatomical-connectome tests. Visual Transformer and same-parameter Hopfield representations show same-input representation-geometry alignment to V1 by RSA and CKA above random-initialization controls, while simple linear neural prediction remains weak. The Hopfield analyses are expressed through matched retrieval-matrix and retrieved-content axes so that routing evidence is not conflated with hidden-state evidence. BDH shows a robust learned functional bridge between in-degree and timescale while retaining dense exact-zero structure. Independently trained static-memory Hopfield architectures show that routing and retrieved content can carry different bridge signs: HopfieldLM is seed-variable, while ViTH has positive routing bridges and negative retrieved-content bridges across seeds. The FORCE text reservoir remains near the bridge null, while sparse recurrent controls occupy other functional and structural regimes. Training and randomization controls identify which effects are learned, but they do not turn the optimizer itself into a biologically plausible learning rule. Individual biological-plausibility claims should therefore be stated as falsifiable multidimensional profiles: which structure, which function, which input condition, and which null model.

\section*{Reproducibility statement}

All quantities needed to interpret the paper are defined in Sections~\ref{sec:definitions}--\ref{sec:metrics}. Table~\ref{tab:claim_evidence} and Appendix~\ref{app:audit_protocol} define the claim--evidence mapping and audit procedure, and Tables~\ref{tab:main_summary}--\ref{tab:learning_controls} include the numerical values used in the main claims. The reported analyses can be reproduced from any equivalent collection of structural matrices and activity traces using the following fully specified operations. First, construct an exact-zero binary support graph and a weighted graph from each fixed matrix, then compute sparsity, in-degree statistics, weighted reciprocity for square matrices, and spectral radius. Second, estimate intrinsic timescale as the first half-height crossing of each unit's autocorrelation and compute the in-degree--timescale bridge on the same node set. Third, when artificial and biological responses share an input axis, compute representational similarity analysis (RSA), centered-kernel alignment (CKA), and cross-validated ridge-regression predictivity on the same stimulus order. For Hopfield-related analyses, additionally extract the retrieval matrix $\mat{R}$ or $\mat{R}_{M}$ and the retrieved content $\mat{C}$ or $\mat{C}_{M}$ as separate measured objects before computing bridge or alignment statistics. Fourth, report the controls used here: density-matched Erdos--Renyi nulls for graph statistics, permutation nulls for bridge statistics, random-initialization controls for trained representations, image-order shuffles for same-input timescales, and key-shuffle controls for the same-parameter Hopfield interpretation. Seed-dependent results should be summarized by the reported mean and standard deviation across seeds; the main seed and control counts are consolidated in Appendix Table~\ref{tab:appendix_settings}. These steps require only the definitions and tables in this paper; no convention outside the paper is required to interpret the results. A companion repository containing the analysis scripts, configuration files, seed lists, derived tables, and figure-reproduction instructions is available at \url{https://anonymous.4open.science/r/empirical-biological-plausibility-7C5A/}.

\section*{Ethics statement}

This work analyzes artificial models and public or derived biological connectome and neural-activity data. It introduces no new human-subject or animal experiments. The main ethical risk is overinterpretation: a model may be called biological because it matches one functional statistic while failing anatomical structure, or vice versa. We reduce that risk by requiring separate structural, functional, same-input, and null-model evidence and by avoiding claims about private thought, consciousness, or global brain-likeness. A second risk is privacy and secondary use of neural data. Although the present analyses use public or derived data, future applications of the audit to human neural or behavioral datasets should preserve consent constraints, de-identification, access controls, and dataset-specific licenses. Finally, biological-plausibility language can be misused to make AI systems appear more human, trustworthy, or clinically meaningful than the evidence warrants. The claim-specific assessment structure above makes such claims auditable and bounded.

\FloatBarrier
\bibliographystyle{plainnat}
\bibliography{references}

@article{alsahili2025data,
  title = {Data {{Matters Most}}: {{Auditing Social Bias}} in {{Contrastive Vision}}--{{Language Models}}},
  author = {Patras, Ioannis and Purver, Matthew},
  year = 2025,
  month = oct,
  journal = {Transactions on Machine Learning Research},
}

@inproceedings{burns2023simplicial,
  title = {Simplicial Hopfield Networks},
  booktitle = {The Eleventh International Conference on Learning Representations ({{ICLR}})},
  author = {Burns, Thomas F. and Fukai, Tomoki},
  year = 2023
}

@article{chaudhuri2015large,
  title = {A {{Large-Scale Circuit Mechanism}} for {{Hierarchical Dynamical Processing}} in the {{Primate Cortex}}},
  author = {Chaudhuri, Rishidev and Knoblauch, Kenneth and Gariel, Marie-Alice and Kennedy, Henry and Wang, Xiao-Jing},
  year = 2015,
  month = oct,
  journal = {Neuron},
  volume = {88},
  number = {2},
  pages = {419--431},
  issn = {08966273},
  doi = {10.1016/j.neuron.2015.09.008},
}

@article{cook2019whole,
  title = {Whole-Animal Connectomes of Both {{Caenorhabditis}} Elegans Sexes},
  author = {Cook, Steven J. and Jarrell, Travis A. and Brittin, Christopher A. and Wang, Yi and Bloniarz, Adam E. and Yakovlev, Maksim A. and Nguyen, Ken C. Q. and Tang, Leo T.-H. and Bayer, Emily A. and Duerr, Janet S. and B{\"u}low, Hannes E. and Hobert, Oliver and Hall, David H. and Emmons, Scott W.},
  year = 2019,
  month = jul,
  journal = {Nature},
  volume = {571},
  number = {7763},
  pages = {63--71},
  issn = {0028-0836, 1476-4687},
  doi = {10.1038/s41586-019-1352-7},
}

@inproceedings{dohmatob2023different,
  title = {A Different Route to Exponential Storage Capacity},
  booktitle = {Associative Memory \& Hopfield Networks ({{AMHN}}) Workshop at {{NeurIPS}} 2023},
  author = {Dohmatob, Elvis},
  year = 2023
}

@article{fukushima1980neocognitron,
  title = {Neocognitron: {{A}} Self-Organizing Neural Network Model for a Mechanism of Pattern Recognition Unaffected by Shift in Position},
  shorttitle = {Neocognitron},
  author = {Fukushima, Kunihiko},
  year = 1980,
  month = apr,
  journal = {Biological Cybernetics},
  volume = {36},
  number = {4},
  pages = {193--202},
  issn = {0340-1200, 1432-0770},
  doi = {10.1007/BF00344251},
  copyright = {http://www.springer.com/tdm},
}

@article{gannamaneni2025detecting,
  title = {Detecting {{Systematic Weaknesses}} in {{Vision Models}} along {{Predefined Human-Understandable Dimensions}}},
  author = {Gannamaneni, Sujan Sai and Rao, Rohil Prakash and Mock, Michael and Akila, Maram and Wrobel, Stefan},
  year = 2025,
  month = jul,
  journal = {Transactions on Machine Learning Research},
}

@inproceedings{gokce2025scaling,
  title = {Scaling {{Laws}} for {{Task-Optimized Models}} of the {{Primate Visual Ventral Stream}}},
  booktitle = {Proceedings of the 42nd {{International Conference}} on {{Machine Learning}}},
  author = {Gokce, Abdulkadir and Schrimpf, Martin},
  year = 2025,
  month = jul,
  volume = {267},
  publisher = {PMLR},
  address = {Vancouver, BC, Canada},
}

@article{kohankhaki2026template,
  title = {Template-{{Based Probes Are Imperfect Lenses}} for {{Counter-}} Factual {{Bias Evaluation}} in {{LLMs}}},
  author = {Kohankhaki, Farnaz and Emerson, D B and Tian, Jacob-Junqi and {Seyyed-Kalantari}, Laleh and Khattak, Faiza Khan},
  year = 2026,
  month = jan,
  journal = {Transactions on Machine Learning Research},
}

@inproceedings{kornblith2019similarity,
  title = {Similarity of {{Neural Network Representations Revisited}}},
  booktitle = {Proceedings of the 36th {{International Conference}} on {{Machine Learning}}},
  author = {Kornblith, Simon and Norouzi, Mohammad and Lee, Honglak and Hinton, Geoffrey},
  year = 2019,
  month = jun,
  volume = {97},
  publisher = {PMLR},
  address = {Long Beach, CA, USA},
}

@misc{kosowski2025bdh,
  title = {The {{Dragon Hatchling}}: {{The Missing Link}} between the {{Transformer}} and {{Models}} of the {{Brain}}},
  shorttitle = {The {{Dragon Hatchling}}},
  author = {Kosowski, Adrian and Uzna{\'n}ski, Przemys{\l}aw and Chorowski, Jan and Stamirowska, Zuzanna and Bartoszkiewicz, Micha{\l}},
  year = 2025,
  publisher = {arXiv},
  doi = {10.48550/ARXIV.2509.26507},
  copyright = {arXiv.org perpetual, non-exclusive license},
}

@article{kriegeskorte2008rsa,
  title = {Representational Similarity Analysis -- Connecting the Branches of Systems Neuroscience},
  author = {Kriegeskorte, Nikolaus},
  year = 2008,
  journal = {Frontiers in Systems Neuroscience},
  issn = {16625137},
  doi = {10.3389/neuro.06.004.2008},
}

@inproceedings{krotov2016dense,
  title = {Dense Associative Memory for Pattern Recognition},
  booktitle = {Proceedings of the 30th International Conference on Neural Information Processing Systems},
  author = {Krotov, Dmitry and Hopfield, John J.},
  year = 2016,
  series = {{{NIPS}}'16},
  pages = {1180--1188},
  publisher = {Curran Associates Inc.},
  address = {Red Hook, NY, USA},
  isbn = {978-1-5108-3881-9}
}

@inproceedings{krotov2021large,
  title = {Large Associative Memory Problem in Neurobiology and Machine Learning},
  booktitle = {International Conference on Learning Representations ({{ICLR}})},
  author = {Krotov, Dmitry and Hopfield, John},
  year = 2021
}

@article{lecun1998gradient,
  title = {Gradient-Based Learning Applied to Document Recognition},
  author = {Lecun, Y. and Bottou, L. and Bengio, Y. and Haffner, P.},
  year = 1998,
  journal = {Proceedings of the IEEE},
  volume = {86},
  number = {11},
  pages = {2278--2324},
  doi = {10.1109/5.726791},
}

@inproceedings{lv2024towards,
  title = {Dendritic {{Localized Learning}}: {{Toward Biologically Plausible Algorithm}}},
  booktitle = {Proceedings of the 42nd {{International Conference}} on {{Machine Learning}}},
  author = {Lv, Changze and Xu, Jingwen and Lu, Yiyang and Wang, Xiaohua and Wang, Zhenghua and Xu, Zhibo and Yu, Di and Du, Xin and Zheng, Xiaoqing and Huang, Xuanjing},
  year = 2025,
  month = jul,
  volume = {267},
  publisher = {PMLR},
  address = {Vancouver, BC, Canada},
}

@misc{martorell2025ergodicity,
  title = {Ergodicity {{Breaking}} and {{High-Dimensional Chaos}} in {{Random Recurrent Networks}}},
  author = {Martorell, Carles and Calvo, Rub{\'e}n and Roig, Adri{\'a}n and Annibale, Alessia and Mu{\~n}oz, Miguel A.},
  year = 2025,
  month = oct,
  number = {arXiv:2510.07932},
  eprint = {2510.07932},
  primaryclass = {cond-mat.dis-nn},
  publisher = {arXiv},
  doi = {10.48550/arXiv.2510.07932},
  archiveprefix = {arXiv},
}

@misc{microns2025functional,
  title = {Functional Connectomics Spanning Multiple Areas of Mouse Visual Cortex},
  author = {{The MICrONS Consortium} and Bae, J. Alexander and Baptiste, Mahaly and Bishop, Caitlyn A. and Bodor, Agnes L. and Brittain, Derrick and Buchanan, JoAnn and Bumbarger, Daniel J. and Castro, Manuel A. and Celii, Brendan and Cobos, Erick and Collman, Forrest and Da Costa, Nuno Ma{\c c}arico and Dorkenwald, Sven and Elabbady, Leila and Fahey, Paul G. and Fliss, Tim and Froudarakis, Emmanouil and Gager, Jay and Gamlin, Clare and {Gray-Roncal}, William and Halageri, Akhilesh and Hebditch, James and Jia, Zhen and Joyce, Emily and Joyce, Justin and Jordan, Chris and Kapner, Daniel and Kemnitz, Nico and Kinn, Sam and Kitchell, Lindsey M. and Koolman, Selden and Kuehner, Kai and Lee, Kisuk and Li, Kai and Lu, Ran and Macrina, Thomas and Mahalingam, Gayathri and Matelsky, Jordan and McReynolds, Sarah and Miranda, Elanine and Mitchell, Eric and Mondal, Shanka Subhra and Moore, Merlin and Mu, Shang and Muhammad, Taliah and Nehoran, Barak and Ogedengbe, Oluwaseun and Papadopoulos, Christos and Papadopoulos, Stelios and Patel, Saumil and Pitkow, Xaq and Popovych, Sergiy and Ramos, Anthony and Clay Reid, R. and Reimer, Jacob and Rivlin, Patricia K. and Rose, Victoria and {Schneider-Mizell}, Casey M. and Seung, H. Sebastian and Silverman, Ben and Silversmith, William and Sterling, Amy and Sinz, Fabian H. and Smith, Cameron L. and Suckow, Shelby and Takeno, Marc and Tan, Zheng H. and Tolias, Andreas S. and Torres, Russel and Turner, Nicholas L. and Walker, Edgar Y. and Wang, Tianyu and Wanner, Adrian and Wester, Brock A. and Williams, Grace and Williams, Sarah and Willie, Kyle and Willie, Ryan and Wong, William and Wu, Jingpeng and Xu, Chris and Yang, Runzhe and Yatsenko, Dimitri and Ye, Fei and Yin, Wenjing and Young, Rob and Yu, Szi-chieh and Xenes, Daniel and Zhang, Chi},
  year = 2021,
  month = jul,
  publisher = {Neuroscience},
  doi = {10.1101/2021.07.28.454025},
  archiveprefix = {Neuroscience},
}

@inproceedings{millidge2022universal,
  title = {Universal {{Hopfield Networks}}: {{A General Framework}} for {{Single-Shot Associative Memory Models}}},
  booktitle = {Proceedings of the 39th {{International Conference}} on {{Machine Learning}}},
  author = {Millidge, Beren and Salvatori, Tommaso and Song, Yuhang and Lukasiewicz, Thomas and Bogacz, Rafal},
  year = 2022,
  month = jul,
  volume = {162},
  publisher = {PMLR},
  address = {Baltimore, MD, USA},
}

@article{monti2024true,
  title = {A {{True-to-the-model Axiomatic Benchmark}} for {{Graph-based Explainers}}},
  author = {Monti, Corrado and Bajardi, Paolo and Bonchi, Francesco and Panisson, Andr{\'e} and Perotti, Alan},
  year = 2024,
  month = apr,
  journal = {Transactions on Machine Learning Research},
}

@article{murray2014hierarchy,
  title = {A Hierarchy of Intrinsic Timescales across Primate Cortex},
  author = {Murray, John D and Bernacchia, Alberto and Freedman, David J and Romo, Ranulfo and Wallis, Jonathan D and Cai, Xinying and {Padoa-Schioppa}, Camillo and Pasternak, Tatiana and Seo, Hyojung and Lee, Daeyeol and Wang, Xiao-Jing},
  year = 2014,
  month = dec,
  journal = {Nature Neuroscience},
  volume = {17},
  number = {12},
  pages = {1661--1663},
  issn = {1097-6256, 1546-1726},
  doi = {10.1038/nn.3862},
}

@article{oh2014mesoscale,
  title = {A Mesoscale Connectome of the Mouse Brain},
  author = {Oh, Seung Wook and Harris, Julie A. and Ng, Lydia and Winslow, Brent and Cain, Nicholas and Mihalas, Stefan and Wang, Quanxin and Lau, Chris and Kuan, Leonard and Henry, Alex M. and Mortrud, Marty T. and Ouellette, Benjamin and Nguyen, Thuc Nghi and Sorensen, Staci A. and Slaughterbeck, Clifford R. and Wakeman, Wayne and Li, Yang and Feng, David and Ho, Anh and Nicholas, Eric and Hirokawa, Karla E. and Bohn, Phillip and Joines, Kevin M. and Peng, Hanchuan and Hawrylycz, Michael J. and Phillips, John W. and Hohmann, John G. and Wohnoutka, Paul and Gerfen, Charles R. and Koch, Christof and Bernard, Amy and Dang, Chinh and Jones, Allan R. and Zeng, Hongkui},
  year = 2014,
  month = apr,
  journal = {Nature},
  volume = {508},
  number = {7495},
  pages = {207--214},
  issn = {1476-4687},
  doi = {10.1038/nature13186},
}

@article{oota2025brain,
  title = {Deep {{Neural Networks}} and {{Brain Alignment}}: {{Brain Encod-}} Ing and {{Decoding}} ({{Survey}})},
  author = {Oota, Subba Reddy and Berlin, {\relax TU} and Chen, Zijiao and Gupta, Manish and Surampudi, Bapi Raju and Jobard, Gael and Alexandre, Frederic and Hinaut, Xavier},
  year = 2024,
  month = dec,
  journal = {Transactions on Machine Learning Research},
}

@misc{ororbia2024review,
  title = {A {{Review}} of {{Neuroscience-Inspired Machine Learning}}},
  author = {Ororbia, Alexander and Mali, Ankur and Kohan, Adam and Millidge, Beren and Salvatori, Tommaso},
  year = 2024,
  month = feb,
  number = {arXiv:2403.18929},
  eprint = {2403.18929},
  primaryclass = {cs.NE},
  publisher = {arXiv},
  doi = {10.48550/arXiv.2403.18929},
  archiveprefix = {arXiv},
}

@inproceedings{ramsauer2021hopfield,
  title = {Hopfield {{Networks}} Is {{All You Need}}},
  booktitle = {The {{Ninth International Conference}} on {{Learning Representations}}},
  author = {Ramsauer, Hubert and Sch{\"a}fl, Bernhard and Lehner, Johannes and Seidl, Philipp and Widrich, Michael and Adler, Thomas and Gruber, Lukas and Holzleitner, Markus and Kreil, David and Kopp, Michael and Klambauer, G{\"u}nter and Brandstetter, Johannes and Hochreiter, Sepp},
  year = 2021,
  month = may,
}

@article{runyan2017distinct,
  title = {Distinct Timescales of Population Coding across Cortex},
  author = {Runyan, Caroline A. and Piasini, Eugenio and Panzeri, Stefano and Harvey, Christopher D.},
  year = 2017,
  month = aug,
  journal = {Nature},
  volume = {548},
  number = {7665},
  pages = {92--96},
  issn = {0028-0836, 1476-4687},
  doi = {10.1038/nature23020},
}

@article{schmidt2018multi,
  title = {A Multi-Scale Layer-Resolved Spiking Network Model of Resting-State Dynamics in Macaque Visual Cortical Areas},
  author = {Schmidt, Maximilian and Bakker, Rembrandt and Shen, Kelly and Bezgin, Gleb and Diesmann, Markus and Van Albada, Sacha Jennifer},
  editor = {Graham, Lyle J.},
  year = 2018,
  month = oct,
  journal = {PLOS Computational Biology},
  volume = {14},
  number = {10},
  pages = {e1006359},
  issn = {1553-7358},
  doi = {10.1371/journal.pcbi.1006359},
}

@misc{schrimpf2018brain,
  title = {Brain-{{Score}}: {{Which Artificial Neural Network}} for {{Object Recognition}} Is Most {{Brain-Like}}?},
  shorttitle = {Brain-{{Score}}},
  author = {Schrimpf, Martin and Kubilius, Jonas and Hong, Ha and Majaj, Najib J. and Rajalingham, Rishi and Issa, Elias B. and Kar, Kohitij and Bashivan, Pouya and {Prescott-Roy}, Jonathan and Geiger, Franziska and Schmidt, Kailyn and Yamins, Daniel L. K. and DiCarlo, James J.},
  year = 2018,
  month = sep,
  publisher = {Neuroscience},
  doi = {10.1101/407007},
  archiveprefix = {Neuroscience},
}

@article{schrimpf2020integrative,
  title = {Integrative {{Benchmarking}} to {{Advance Neurally Mechanistic Models}} of {{Human Intelligence}}},
  author = {Schrimpf, Martin and Kubilius, Jonas and Lee, Michael J. and Ratan Murty, N. Apurva and Ajemian, Robert and DiCarlo, James J.},
  year = 2020,
  month = nov,
  journal = {Neuron},
  volume = {108},
  number = {3},
  pages = {413--423},
  issn = {08966273},
  doi = {10.1016/j.neuron.2020.07.040},
}

@article{sompolinsky1988chaos,
  title = {Chaos in Random Neural Networks},
  author = {Sompolinsky, H. and Crisanti, A. and Sommers, H. J.},
  year = 1988,
  month = jul,
  journal = {Physical Review Letters},
  volume = {61},
  number = {3},
  pages = {259--262},
  publisher = {American Physical Society},
  doi = {10.1103/PhysRevLett.61.259}
}

@article{sucholutsky2025aligned,
  title = {Getting Aligned on Representational Alignment},
  author = {Sucholutsky, Ilia and Muttenthaler, Lukas and Weller, Adrian and Peng, Andi and Bobu, Andreea and Kim, Been and Love, Bradley C and Cueva, Christopher J and Grant, Erin and Groen, Iris and Achterberg, Jascha and Tenenbaum, Joshua B and Collins, Katherine M and Hermann, Katherine L and Oktar, Kerem and Greff, Klaus and Hebart, Martin N and Cloos, Nathan and Kriegeskorte, Nikolaus and Jacoby, Nori and Marjieh, Raja and Geirhos, Robert and Chen, Sherol and Kornblith, Simon and Rane, Sunayana and Konkle, Talia and O'Connell, Thomas P and Unterthiner, Thomas and M{\"u}ller, Klaus-Robert and Toneva, Mariya and Griffiths, Thomas L},
  year = 2025,
  month = oct,
  journal = {Transactions on Machine Learning Research},
}

@article{sussillo2009force,
  title = {Generating {{Coherent Patterns}} of {{Activity}} from {{Chaotic Neural Networks}}},
  author = {Sussillo, David and Abbott, L.F.},
  year = 2009,
  month = aug,
  journal = {Neuron},
  volume = {63},
  number = {4},
  pages = {544--557},
  issn = {08966273},
  doi = {10.1016/j.neuron.2009.07.018},
}

@article{varshney2011structural,
  title = {Structural {{Properties}} of the {{Caenorhabditis}} Elegans {{Neuronal Network}}},
  author = {Varshney, Lav R. and Chen, Beth L. and Paniagua, Eric and Hall, David H. and Chklovskii, Dmitri B.},
  editor = {Sporns, Olaf},
  year = 2011,
  month = feb,
  journal = {PLoS Computational Biology},
  volume = {7},
  number = {2},
  pages = {e1001066},
  issn = {1553-7358},
  doi = {10.1371/journal.pcbi.1001066},
}

@inproceedings{vaswani2017attention,
  title = {Attention Is {{All}} You {{Need}}},
  booktitle = {31st {{Conference}} on {{Neural Information Processing Systems}} ({{NIPS}} 2017)},
  author = {Vaswani, Ashish and Shazeer, Noam and Parmar, Niki and Uszkoreit, Jakob and Jones, Llion and Gomez, Aidan N and Kaiser, {\L}ukasz and Polosukhin, Illia},
  year = 2017,
  month = dec,
  address = {Long Beach, CA, USA},
}

@misc{yang2026neurolora,
  title = {{{NeuroLoRA}}: {{Context-Aware Neuromodulation}} for {{Parameter-Efficient Multi-Task Adaptation}}},
  shorttitle = {{{NeuroLoRA}}},
  author = {Yang, Yuxin and Zhang, Haoran and Li, Mingxuan and Xu, Jiachen and Shen, Ruoxi and Wang, Zhenyu and Liu, Tianhao and Chen, Siqi and Huang, Weilin},
  year = 2026,
  month = mar,
  number = {arXiv:2603.12378},
  eprint = {2603.12378},
  primaryclass = {cs.LG},
  publisher = {arXiv},
  doi = {10.48550/arXiv.2603.12378},
  archiveprefix = {arXiv},
}

@misc{zenari2026topological,
  title = {Topological {{Origin}} of the {{Diversity}} of {{Timescales}} in {{Recurrent Neural Circuits}}},
  author = {Zenari, Marco and Taffarello, Luca and Mazzucato, Luca and Maritan, Amos and Suweis, Samir},
  year = 2026,
  month = mar,
  number = {arXiv:2603.04149},
  eprint = {2603.04149},
  primaryclass = {q-bio.NC},
  publisher = {arXiv},
  doi = {10.48550/arXiv.2603.04149},
  archiveprefix = {arXiv},
}

@article{zhao2024agale,
  title = {{{AGALE}}: {{A Graph-Aware Continual Learning Evaluation Framework}}},
  author = {Zhao, Tianqi and Zhao, T and Hanjalic, Alan and Hanjalic, A and Khosla, Megha and Khosla, M},
  year = 2024,
  month = jun,
  journal = {Transactions on Machine Learning Research},
}

@inproceedings{zou2025flylora,
  title = {{{FlyLoRA}}: {{Boosting Task Decoupling}} and {{Parameter Efficiency}} via {{Implicit Rank-Wise Mixture-of-Experts}}},
  booktitle = {39th {{Conference}} on {{Neural Information Processing Systems}} ({{NeurIPS}} 2025)},
  author = {Zou, Heming and Zang, Yunliang and Xu, Wutong and Zhu, Yao and Ji, Xiangyang},
  year = 2025,
  month = dec,
  address = {San Diego, CA, USA},
}
\newpage
\appendix

\section{Claim-specific audit protocol}
\label{app:audit_protocol}

\begin{center}
\begin{minipage}{0.96\textwidth}
\textbf{Algorithm: Claim-specific biological-plausibility audit protocol.}

\textbf{Input:} structural matrices $\mathcal{W}$, activity traces or routing matrices $\mathcal{H}$, optional biological responses $\mathcal{Y}$ measured on the same input axis, and a declared biological-plausibility claim $c$.

\textbf{Output:} an audit profile $\mathcal{P}=\{\text{claim family},\text{object},\text{metric},\text{controls},\text{conclusion},\text{failure mode}\}$; the output is not a scalar biological-plausibility score.

\textbf{Steps:}
\begin{enumerate}[leftmargin=1.4em,itemsep=1pt,topsep=2pt]
    \item Identify the claim family: anatomical structure, functional state or routing, same-input brain alignment, or structure--function bridge.
    \item Select the corresponding measured object: a fixed graph, an activity-derived graph, a stimulus-aligned response matrix, or a paired structure--activity statistic.
    \item Compute the metrics in Sections~\ref{sec:definitions}--\ref{sec:metrics}, keeping measurement units and node definitions explicit.
    \item Apply the relevant controls: density-matched graph nulls, permutation nulls, random-initialization controls, stimulus-order shuffles, or retrieval-key shuffles.
    \item State the conclusion with its failure mode, without collapsing heterogeneous evidence into a single biological-plausibility score.
\end{enumerate}
\end{minipage}
\end{center}

\section{Two Hopfield objects used in the audit}
\label{app:transformer_hopfield}

This appendix distinguishes the two Hopfield constructions used in the experiments. The \emph{Transformer-equivalent modern Hopfield interpretation} is an algebraic re-expression of a Transformer attention head and therefore shares the same learned parameters. The \emph{independently trained static-memory Hopfield architectures}, HopfieldLM and ViTH, are separate models whose memory banks are learned as parameters. This distinction is important for the audit: the first construction supports functional retrieval statements about an existing Transformer, while the second supports architecture-level comparisons between separately trained Hopfield systems and other trained models. The notation follows scaled dot-product attention \citep{vaswani2017attention} and the continuous/key-value modern Hopfield formulation \citep{ramsauer2021hopfield,millidge2022universal}.

\paragraph{Provenance of the equations.} The single-head attention equations below restate the standard scaled dot-product attention computation. The modern-Hopfield retrieval equations restate the continuous associative-memory update used to relate attention to Hopfield retrieval. The proposition is not a new Hopfield-network theorem; it records the algebraic equivalence needed for the audit's measured objects. The static-memory equations in Section~\ref{app:static_memory_hopfield} are this paper's experimental model specification: they instantiate the same dot-product retrieval rule with learned memory slots and are equivalent to cross-attention over learned memory slots, not to self-attention over the current sequence.

\subsection{Transformer-equivalent modern Hopfield interpretation}

The same-parameter Hopfield interpretation used for the Transformer and V1T rows is derived from a standard attention head. The result is an algebraic equivalence at the level of the input-conditioned update. It does not introduce a new fixed anatomical graph: the learned projection matrices are the same as in the Transformer. The audit separates two functional objects produced by this update: the retrieval matrix $\mat{P}$ and the retrieved content $\mat{P}\mat{V}$.

\paragraph{Single-head Transformer attention.}
Let $\mat{Y}\in\mathbb{R}^{N\times d_y}$ be a matrix of $N$ source tokens or stored patterns, and let $\mat{R}\in\mathbb{R}^{S\times d_r}$ be a matrix of $S$ query states. A single attention head with learned projections
\begin{equation}
    \mat{W}_Q\in\mathbb{R}^{d_r\times d_k},\qquad
    \mat{W}_K\in\mathbb{R}^{d_y\times d_k},\qquad
    \mat{W}_V\in\mathbb{R}^{d_y\times d_v}
\end{equation}
forms
\begin{equation}
    \mat{Q}=\mat{R}\mat{W}_Q,
    \qquad
    \mat{K}=\mat{Y}\mat{W}_K,
    \qquad
    \mat{V}=\mat{Y}\mat{W}_V .
    \label{eq:transformer_qkv_appendix}
\end{equation}
With inverse temperature $\beta$ (the usual Transformer choice is $\beta=1/\sqrt{d_k}$), the attention output is
\begin{equation}
    \mathrm{Attn}_\beta(\mat{R},\mat{Y})
    =\mathrm{softmax}_{\mathrm{row}}\!\left(\beta \mat{Q}\mat{K}^{\top}\right)\mat{V},
    \label{eq:transformer_attention_appendix}
\end{equation}
where the softmax is applied separately to each query row \citep{vaswani2017attention}. Equations~(\ref{eq:transformer_qkv_appendix})--(\ref{eq:transformer_attention_appendix}) are prior notation, specialized here to expose the retrieval matrix and retrieved-content objects used in the audit.

\paragraph{Modern Hopfield retrieval.}
A continuous modern Hopfield update stores key patterns $\mat{k}_1,\ldots,\mat{k}_N\in\mathbb{R}^{d_k}$ and, for a query $\mat{q}\in\mathbb{R}^{d_k}$, computes a similarity vector and a softmax retrieval distribution \citep{ramsauer2021hopfield,millidge2022universal}
\begin{equation}
    \mat{p}(\mat{q})
    =\mathrm{softmax}\!\left(\beta [\mat{k}_1^\top\mat{q},\ldots,\mat{k}_N^\top\mat{q}]\right).
    \label{eq:hopfield_distribution_appendix}
\end{equation}
The content returned by a key-value Hopfield retrieval layer is the weighted sum of associated value patterns $\mat{v}_1,\ldots,\mat{v}_N\in\mathbb{R}^{d_v}$:
\begin{equation}
    \mat{z}(\mat{q})=\sum_{i=1}^{N} p_i(\mat{q})\mat{v}_i.
    \label{eq:hopfield_content_single_appendix}
\end{equation}
For all $S$ queries at once, with keys stacked as the rows of $\mat{K}$ and values stacked as the rows of $\mat{V}$, this becomes
\begin{equation}
    \mathrm{Hop}_\beta(\mat{Q},\mat{K},\mat{V})
    =\mathrm{softmax}_{\mathrm{row}}\!\left(\beta \mat{Q}\mat{K}^{\top}\right)\mat{V}.
    \label{eq:hopfield_retrieval_appendix}
\end{equation}
Equations~(\ref{eq:hopfield_distribution_appendix})--(\ref{eq:hopfield_retrieval_appendix}) restate the prior key-value modern Hopfield retrieval update \citep{ramsauer2021hopfield,millidge2022universal}. The softmax matrix in (\ref{eq:hopfield_retrieval_appendix}) is the same matrix as the Transformer attention matrix in (\ref{eq:transformer_attention_appendix}) after identifying Transformer queries, keys, and values with Hopfield queries, memory addresses, and associated contents. This matrix is the retrieval matrix $\mat{P}$; multiplying it by $\mat{V}$ gives the retrieved content $\mat{P}\mat{V}$, which is identical to the Transformer attention output before later residual or feed-forward transformations.

\paragraph{Proposition used for the audit.}
For any single-head Transformer attention map specified by $(\mat{W}_Q,\mat{W}_K,\mat{W}_V,\beta)$ and any input pair $(\mat{R},\mat{Y})$, there exists a key-value modern Hopfield retrieval layer with query matrix $\mat{Q}=\mat{R}\mat{W}_Q$, key memory $\mat{K}=\mat{Y}\mat{W}_K$, value memory $\mat{V}=\mat{Y}\mat{W}_V$, and inverse temperature $\beta$ whose output is exactly the Transformer attention output. Conversely, any dot-product, softmax-separated key-value Hopfield retrieval layer of the form in (\ref{eq:hopfield_retrieval_appendix}) is implementable as a Transformer attention head with the same $\mat{Q}$, $\mat{K}$, and $\mat{V}$.

\paragraph{Proof.}
Both mechanisms compute the same row-wise probability matrix
\begin{equation}
    \mat{P}=\mathrm{softmax}_{\mathrm{row}}\!\left(\beta\mat{Q}\mat{K}^{\top}\right),
\end{equation}
and both return $\mat{P}\mat{V}$. Equality follows directly. The self-attention case is obtained by setting $\mat{R}=\mat{Y}$. A causal or structural mask $\mat{M}_{\mathrm{mask}}\in\mathbb{R}^{S\times N}\cup\{-\infty\}$ is handled by replacing the logits with $\beta\mat{Q}\mat{K}^{\top}+\mat{M}_{\mathrm{mask}}$; this is equivalent to restricting the Hopfield retrieval distribution to the permitted memory addresses. Multi-head attention is the concatenation of independent Hopfield retrieval layers, one per head, followed by the shared output projection $\mat{W}_O$.

\subsection{Independently trained static-memory Hopfield architectures}
\label{app:static_memory_hopfield}

The updated Hopfield experiments also include separately trained Hopfield architectures. These systems are not the Transformer-equivalent Hopfield interpretation above. Equations~(\ref{eq:static_memory_bank_appendix})--(\ref{eq:static_hopfield_appendix}) define the experimental static-memory architectures used in this paper, by applying the same dot-product retrieval rule to learned memory slots. Each Hopfield layer has a learned, input-independent memory bank
\begin{equation}
    \mat{M}_{\mathrm{mem}}\in\mathbb{R}^{N_{\mathrm{mem}}\times D},
    \label{eq:static_memory_bank_appendix}
\end{equation}
which is optimized with the rest of the model. Given token or patch states $\mat{H}\in\mathbb{R}^{S\times D}$, a static-memory Hopfield layer forms
\begin{equation}
    \mat{Q}=\mat{H}\mat{W}_Q,
    \qquad
    \mat{K}=\mat{M}_{\mathrm{mem}}\mat{W}_K,
    \qquad
    \mat{V}=\mat{M}_{\mathrm{mem}}\mat{W}_V,
    \label{eq:static_qkv_appendix}
\end{equation}
and returns
\begin{equation}
    \mat{Z}=\mathrm{softmax}_{\mathrm{row}}\!\left(\beta\mat{Q}\mat{K}^{\top}\right)\mat{V}.
    \label{eq:static_hopfield_appendix}
\end{equation}
Equation~(\ref{eq:static_hopfield_appendix}) is equivalent to cross-attention over learned memory slots \citep{vaswani2017attention}, not to self-attention over the current sequence. The memory keys and values are fixed after training for a given trained parameter setting and are not generated from the current input tokens or image patches. Therefore the structural object for HopfieldLM and ViTH is the learned static memory bank together with the surrounding learned residual parameters. Functionally, we again separate the retrieval matrix from the retrieved content: $\mat{P}_M=\mathrm{softmax}_{\mathrm{row}}(\beta\mat{Q}\mat{K}^{\top})$ measures routing over memory slots, while $\mat{P}_M\mat{V}$ measures returned content. This separation is original to the present audit protocol; the dot-product retrieval operation itself follows the prior attention/Hopfield formulation.

In the language experiment, HopfieldLM is trained from scratch on TinyShakespeare with a learned static memory bank ($N_{\mathrm{mem}}=4096$) and evaluated on the same token axis as the language Transformer, BDH, and FORCE language reservoir. In the visual experiment, ViTH is trained independently on the Sensorium/GrayImageNet setting with a learned static memory bank ($N_{\mathrm{mem}}=512$) and is evaluated on the same image axis as V1T-Transformer, the V1T-Hopfield interpretation, FORCE-visual, and Sensorium V1. Both HopfieldLM and ViTH are run with three independent seeds.

\paragraph{Implication for the audit.}
The two Hopfield settings answer different questions. The Transformer-equivalent Hopfield interpretation shares the Transformer's input-independent structural parameters; its distinct measured objects are functional, namely the retrieval matrix $\mat{P}$ and retrieved content $\mat{P}\mat{V}$. This justifies parameter-preserving controls such as key shuffling while avoiding a separate anatomical-connectome claim for the interpretation. HopfieldLM and ViTH, in contrast, are independently trained architectures with their own learned static memory banks, so their bridge statistics are architecture-level comparisons. In the two-mode analysis, same-parameter interpretations are near null under both modes. HopfieldLM remains seed-variable ($B_P=+0.093\pm0.111$, $B_C=+0.032\pm0.181$), while ViTH shows a consistent split ($B_P=+0.130\pm0.071$, $B_C=-0.253\pm0.082$). The comparison therefore supports the bounded claim made in the main text: static-memory Hopfield architectures can develop structure--function coupling, but routing and retrieved content can carry opposite bridge signs.

\section{Formal relation between FORCE and SCS chaotic random rate networks}
\label{app:force_scs}

This appendix justifies the use of First-Order Reduced and Controlled Error (FORCE) networks as Sompolinsky--Crisanti--Sommers (SCS)-class chaotic recurrent neural networks in the audit. The justification is structural and dynamical: the untrained generator is an SCS random rate network, feedback adds a low-rank controlled perturbation, and the learning rule changes readout or recurrent parameters on top of that chaotic substrate.

\paragraph{SCS base model.}
A standard SCS random rate network can be written in vector form as
\begin{equation}
    \tau \dot{\mat{x}}(t)=-\mat{x}(t)+g\mat{J}\,\phi(\mat{x}(t)),
    \label{eq:scs_base}
\end{equation}
where $\mat{x}\in\mathbb{R}^N$ is the state vector, $\phi$ is a saturating nonlinearity such as $\tanh$, $g$ is a gain parameter, and $\mat{J}$ is a quenched random matrix with entries scaled as $O(N^{-1/2})$ so that recurrent input remains finite as $N$ grows \citep{sompolinsky1988chaos,martorell2025ergodicity}. A sparse Bernoulli--Gaussian version with connection probability $p$ and nonzero variance $1/(pN)$ has the same extensive input scaling and is therefore SCS-type for the present graph-level comparison. Around the zero fixed point, using $\phi(0)=0$ and $\phi'(0)=1$, the linearization is
\begin{equation}
    \tau \dot{\mat{x}}(t)=(-\mat{I}+g\mat{J})\mat{x}(t).
\end{equation}
For the classical dense ensemble, the transition from quiescent dynamics to self-sustained irregular activity occurs when the effective gain crosses the SCS chaotic regime. This is the dynamical substrate used by FORCE before task control is learned \citep{sussillo2009force}.

\paragraph{FORCE generator as an SCS submodel.}
A readout-feedback FORCE generator has firing rates $\mat{r}(t)=\phi(\mat{x}(t))$, output
\begin{equation}
    \mat{z}(t)=\mat{W}_{\mathrm{out}}(t)^\top \mat{r}(t),
\end{equation}
and generator dynamics of the form
\begin{equation}
    \tau \dot{\mat{x}}(t)
    =-\mat{x}(t)+g\mat{J}\mat{r}(t)+\mat{U}\mat{z}(t)+\mat{B}\mat{u}_{\mathrm{in}}(t),
    \label{eq:force_generator}
\end{equation}
where $\mat{U}$ maps outputs back into the generator and $\mat{B}\mat{u}_{\mathrm{in}}(t)$ denotes optional external inputs or control signals. Setting $\mat{U}=0$, $\mat{B}\mat{u}_{\mathrm{in}}(t)=0$, and holding $\mat{W}_{\mathrm{out}}$ irrelevant reduces \eqref{eq:force_generator} exactly to \eqref{eq:scs_base}. Thus the SCS model is a submodel of the FORCE architecture.

\paragraph{Closed-loop FORCE as a low-rank perturbation of SCS.}
Substituting the readout into the feedback term gives
\begin{equation}
    \tau \dot{\mat{x}}(t)
    =-\mat{x}(t)+\left(g\mat{J}+\mat{U}\mat{W}_{\mathrm{out}}(t)^\top\right)\phi(\mat{x}(t))
    +\mat{B}\mat{u}_{\mathrm{in}}(t).
    \label{eq:force_low_rank}
\end{equation}
If the output dimension is $m$, the feedback correction $\mat{U}\mat{W}_{\mathrm{out}}(t)^\top$ has rank at most $m$. Readout-only FORCE is therefore an SCS random recurrent matrix plus a trained low-rank feedback term. The random matrix $g\mat{J}$ supplies high-dimensional chaotic variability; the trained low-rank term and any control input shape that variability into a task trajectory. When FORCE modifies recurrent weights directly, the effective recurrent matrix can be written as
\begin{equation}
    \mat{J}_{\mathrm{eff}}(t)=g\mat{J}_0+\Delta \mat{J}(t),
\end{equation}
where $\mat{J}_0$ is the SCS-type random initialization and $\Delta\mat{J}(t)$ is the task-induced update. This full recurrent version remains anchored in the same random chaotic rate-network class while moving the learned correction from the readout-feedback path into the recurrent matrix.

\paragraph{Implication for the audit.}
In the present paper, FORCE is used as a controlled SCS-class chaotic reservoir. Its structural graph is the fixed random recurrent support, optionally augmented by explicit feedback and readout matrices when those paths are part of the claim. Its functional graph is extracted from activity correlations, intrinsic timescales, Jacobians, or perturbation responses under the input or autonomous condition being tested. The phrase ``FORCE/SCS-type RNN'' in the main text therefore has a precise meaning: it denotes an SCS random rate network embedded in the FORCE task-control formalism, with feedback or learning acting as a low-rank or recurrent correction to the chaotic generator.

\section{Additional discussion}
\label{app:additional_discussion}

\paragraph{Why a biological bridge can be negative.} The bridge statistic $\bridge=\mathrm{corr}(\indeg,\tau)$ is motivated by models in which recurrent input and partial symmetry create slow effective self-coupling. Biological circuits supply several mechanisms that can reverse or weaken this relationship. First, hubness is task- and area-dependent. In early sensory or sensorimotor circuits, high-input units can be fast relays driven by many rapidly changing sources; in higher-order association circuits, high-input units can integrate recurrent context over longer windows. Area-level studies of primate cortex report longer intrinsic timescales in higher cortical areas \citep{murray2014hierarchy,runyan2017distinct}, while large-scale models connect these gradients to recurrent inter-area connectivity \citep{chaudhuri2015large,schmidt2018multi}. Second, scalar in-degree ignores biological attributes that affect integration: excitatory or inhibitory sign, synapse size, dendritic location, gap junctions, neuromodulators, cell class, and whether inputs are feedforward, recurrent, or feedback. Third, recorded subgraphs can invert relationships in the full circuit because unobserved inputs and unrecorded slow modulatory variables are omitted. Fourth, effective in-degree inferred by Granger causality measures predictive drive in a state, so a fast follower neuron can have high effective in-degree and short autocorrelation. These mechanisms make a negative bridge biologically plausible, especially in compact sensorimotor circuits and state-dependent functional graphs.

\paragraph{What the current negative biological bridges imply.} In our C.~elegans anatomical reference, the negative bridge is weak, while the Granger-causality effective graph has a stronger negative bridge. The Allen functional reference is also negative, and the MICrONS functional reference is near zero. These values caution against treating positive $\bridge$ as a generic sign of biology. A positive bridge is evidence for one mechanistic story: high-input units acting as slow integrators. A negative bridge supports an alternate story: high-input units acting as fast driven relays or inhibitory-control targets. The audit is useful because it distinguishes these mechanisms instead of forcing both into a single plausibility score.

\paragraph{Why linear neural prediction can be negative while RSA and CKA are positive.} RSA and CKA evaluate population representation geometry over a shared image set. Linear predictivity evaluates whether a calibrated mapping from artificial features to each held-out neuron response beats the held-out mean response. Negative $R^2$ indicates worse-than-mean prediction under that readout and split. It can coexist with positive RSA or CKA when a model captures image similarity structure while losing neuron-specific axes. In V1, likely contributors include retinotopic receptive-field mismatch, spatial pooling of intermediate features, low reliability for some neurons, behavioral or arousal variance absent from the image-only model, finite sample size, and ridge regularization that is adequate for correlation yet poorly calibrated for squared error. Reporting all three quantities keeps the positive geometry result and the weak encoding result visible.

\paragraph{Metric-local plausibility examples.} The assay supports statements of the form ``model X is more plausible than model Y under metric M.'' Under exact-zero structural sparsity, the barrel-cortex-inspired and Dale's-law recurrent networks are closer to biological anatomy than dense Transformer, same-parameter Hopfield interpretation, HopfieldLM, ViTH, or BDH parameter matrices. Under same-input RSA and CKA, trained V1T-Transformer and the V1T-Hopfield interpretation are closer to Sensorium V1 response geometry than their random-initialization controls. Under cross-validated linear neural prediction, the current visual features give weak neuron-wise encoding evidence. Under the in-degree--timescale bridge, BDH has stronger null-tested positive artificial evidence than the dense Transformer and the static-memory Hopfield architectures in this study, while biological references show that positive bridge direction is circuit-dependent. These metric-local statements are stronger and more transparent than a global plausibility ranking.

\paragraph{Practical diagnostics suggested by the negative results.} For bridge analysis, future work should separate excitatory and inhibitory in-degree, chemical and electrical synapses, sensory/interneuron/motor classes, and full-graph versus recorded-subgraph degree. It should also report Spearman as well as Pearson bridge correlations and bootstrap confidence intervals over nodes. For neural prediction, future work can report per-neuron $R^2$ distributions, median and variance-weighted $R^2$, reliability-filtered results, nested selection of ridge regularization, receptive-field-preserving features, and behavioral covariates when available. These diagnostics would turn negative bridge and negative $R^2$ outcomes from qualitative caveats into mechanistic constraints.

\section{Additional metric details}
\label{app:metrics}

\paragraph{Exact-zero versus thresholded graphs.} Exact-zero graphs answer the anatomical question: is an edge physically or parametrically present? Thresholded graphs answer a different robustness question: what graph would remain if small weights were ignored? We report both but treat exact-zero sparsity as the primary anatomical metric.

\paragraph{Activation-correlation graphs.} An activation-correlation graph is a functional graph whose edges are defined by $|\mathrm{corr}(h_i,h_j)|$ above a threshold. It can be sparse and degree-heterogeneous even when the underlying weights are dense. It should therefore be interpreted as functional connectivity.

\paragraph{Permutation null for bridge statistics.} For each model, we keep the multiset of in-degree values and the multiset of timescale values fixed, randomly permute the in-degree labels across units, and recompute $\bridge$. The reported $z$ score is $(r_{\mathrm{obs}}-\mu_{\mathrm{null}})/\sigma_{\mathrm{null}}$. Positive-tail and negative-tail $p$ values count the fraction of null samples at least as extreme in the corresponding direction.

\paragraph{Trained-versus-random control.} The trained-versus-random control compares a trained model to a randomly initialized model with the same nominal architecture. A bridge or brain-alignment score that appears only after training is evidence that the association is learned over an architectural artifact.

\paragraph{Representational alignment controls.} RSA and CKA are computed on the same image set for model representations and biological V1 responses. Random-initialization controls keep the architecture fixed but remove training. For each trained score $s_{\mathrm{trained}}$, the descriptive random-control $z$ score is $(s_{\mathrm{trained}}-\mu_{\mathrm{random}})/\sigma_{\mathrm{random}}$, where the mean and standard deviation are computed across five random initializations. Image-order shuffles keep the set of images fixed but change the order used for autocorrelation-based timescale estimates. Retrieval-specific controls are interpreted by object: key or memory-address shuffles perturb the retrieval matrix, while value or memory-content shuffles test whether retrieved content is carrying the alignment signal. The Hopfield key-shuffle control randomizes rows of the key projection used in the same-parameter Hopfield interpretation while keeping the rest of the visual pipeline fixed.

\section{Dataset, preprocessing, and seed/control details}
\label{app:dataset_details}

\paragraph{Structural references.} The anatomical references are treated as weighted directed matrices when possible. The C.~elegans matrices are neuron-by-neuron chemical-synapse counts. The MICrONS electron-microscopy reference is used as a sparse visual-cortex adjacency. Allen Mouse projection data are used as mesoscale projection-strength matrices. Sparse recurrent controls include Dale-constrained and barrel-cortex-inspired recurrent neural networks; they are controls for sparsity and excitatory/inhibitory structure, not complete biological reconstructions.

\paragraph{Stimulus-aligned visual assay.} Same-input visual analyses use a common GrayImageNet image axis. V1T-Transformer, V1T-Hopfield, ViTH, FORCE-visual, and Sensorium V1 rows are compared only when the artificial representation and the biological response are indexed by the same visual stimulus order. V1T-Transformer denotes a Transformer-based visual model trained for V1 response prediction; V1T-Hopfield denotes the same model interpreted through the same-parameter Hopfield interpretation. The V1T-Hopfield interpretation can be measured either as a patch-to-patch retrieval matrix or as retrieved patch content; these are separate rows in the measurement ontology even when they come from the same parameters. ViTH denotes an independently trained static-memory Hopfield visual model evaluated on the same image axis. Language-model rows are included only as reference baselines and are separated visually from same-input visual rows.

\paragraph{Language and bridge assays.} Text-domain models are evaluated along a token axis. HopfieldLM is an independently trained static-memory language model evaluated on the same TinyShakespeare token axis as BDH and the language baselines. The BDH bridge statistics use the association between unit in-degree and autocorrelation timescale in the learned functional graph. Seed-dependent BDH results summarize three training seeds and saved training states spaced every 300 updates up to the final training state. Held-out bridge values are computed on a split not used for the corresponding training-trace summary.

\paragraph{Nulls and controls.} Graph nulls use density-matched Erdos--Renyi graphs or degree-preserving label shuffles when applicable. Bridge permutation tests use 1000 permutations of in-degree labels. Random-initialization controls use the same nominal architecture as the trained visual model and differ only in learned parameters. Image-order shuffles preserve the multiset of images and responses but disrupt the temporal order used by autocorrelation-based timescale estimates. Hopfield key-shuffle controls perturb the key projection used by the same-parameter Hopfield interpretation while leaving the remaining visual pipeline fixed. Retrieval-matrix and retrieved-content controls should be interpreted separately: address shuffles target routing, while value or memory-slot shuffles target the content returned by routing. HopfieldLM and ViTH use three independently trained seeds, so their seed variability is treated as part of the empirical result rather than as nuisance variation.

\begin{table}[ht]
\centering
\footnotesize
\caption{Consolidated reproducibility settings for the main controls. The values are listed here to make the audit protocol inspectable from the paper alone.}
\label{tab:appendix_settings}
\resizebox{\linewidth}{!}{%
\begin{tabular}{p{0.24\linewidth}p{0.18\linewidth}p{0.28\linewidth}p{0.25\linewidth}}
\toprule
Setting & Value & Role in the audit & Primary use \\
\midrule
GrayImageNet images & 500 images & Shared input axis for artificial visual models and Sensorium V1 responses & Same-input visual timescale and alignment assay \\
Sensorium V1 units & 1000 neurons & Biological response subset for representation geometry and ridge predictivity & RSA, CKA, and linear predictivity \\
Random visual initializations & 5 initializations & Descriptive control distribution for trained visual representations & RSA/CKA random-control $z$ scores \\
Bridge permutations & 1000 permutations & Null distribution for in-degree--timescale bridge statistics & Permutation $z$ scores and tail probabilities \\
BDH training seeds & 3 seeds & Seed robustness for the learned bridge claim & Training and held-out bridge summaries \\
BDH save interval & 300 updates & Training-trajectory sampling resolution & Bridge growth and robustness over training \\
Final BDH update & 3000 updates & Endpoint for the reported trained bridge summaries & Train and held-out bridge estimates \\
Image-order shuffle & Preserve image set, randomize order & Test whether autocorrelation-based visual timescales depend on stimulus order & V1T and same-parameter Hopfield visual controls \\
Hopfield key shuffle & Row shuffle of key projection & Perturb the retrieval matrix while preserving the visual pipeline & same-parameter Hopfield routing control \\
Value or memory-content shuffle & Shuffle value vectors or learned memory slots when available & Test whether retrieved content rather than routing carries the bridge or alignment signal & Retrieval-content control \\
HopfieldLM seeds & 3 independently trained seeds & Test seed stability of static-memory language bridge & TinyShakespeare Hopfield architecture \\
ViTH seeds & 3 independently trained seeds & Test seed stability of static-memory visual bridge & Sensorium-trained Hopfield architecture \\
\bottomrule
\end{tabular}%
}
\end{table}

\paragraph{Reproducibility artifacts.} The repository listed in the reproducibility statement contains the machine-readable tables, configuration files, seed lists, and figure-generation instructions. These artifacts are supplementary to the definitions and numerical summaries in the paper; the paper can be interpreted without inspecting the repository.

\section{Additional control visualization}
\label{app:additional_control_visualization}

\begin{figure}[H]
\centering
\includegraphics[width=0.72\linewidth]{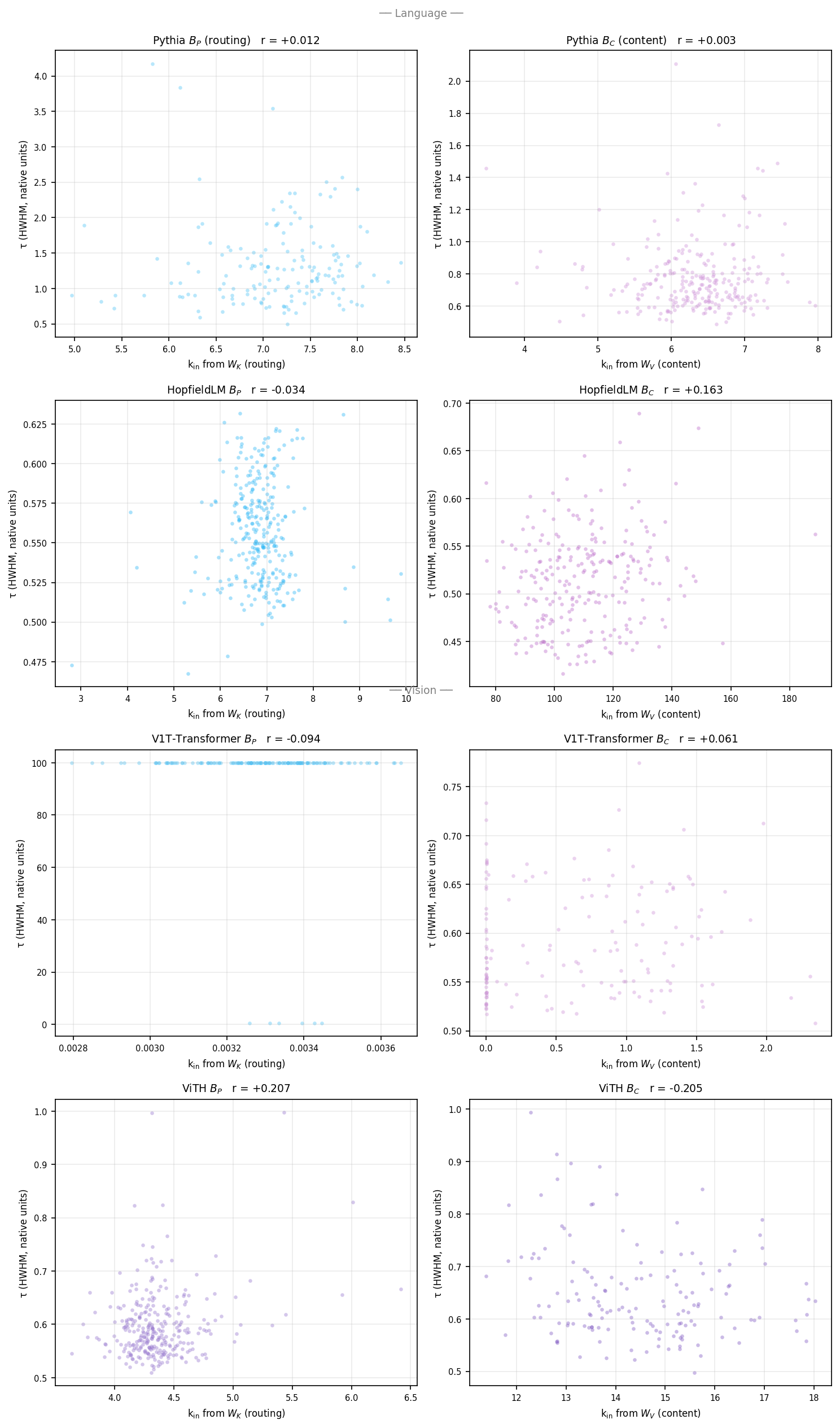}
\caption{Two-mode in-degree--timescale scatter plots for retrieval-matrix and retrieved-content axes. These plots visualize the bridge correlations summarized in Table~\ref{tab:two_modes} and show that routing and content can carry different structure--function relationships.}
\label{fig:two_modes_scatter}
\end{figure}

\begin{figure}[ht]
    \centering
    \includegraphics[width=0.68\linewidth]{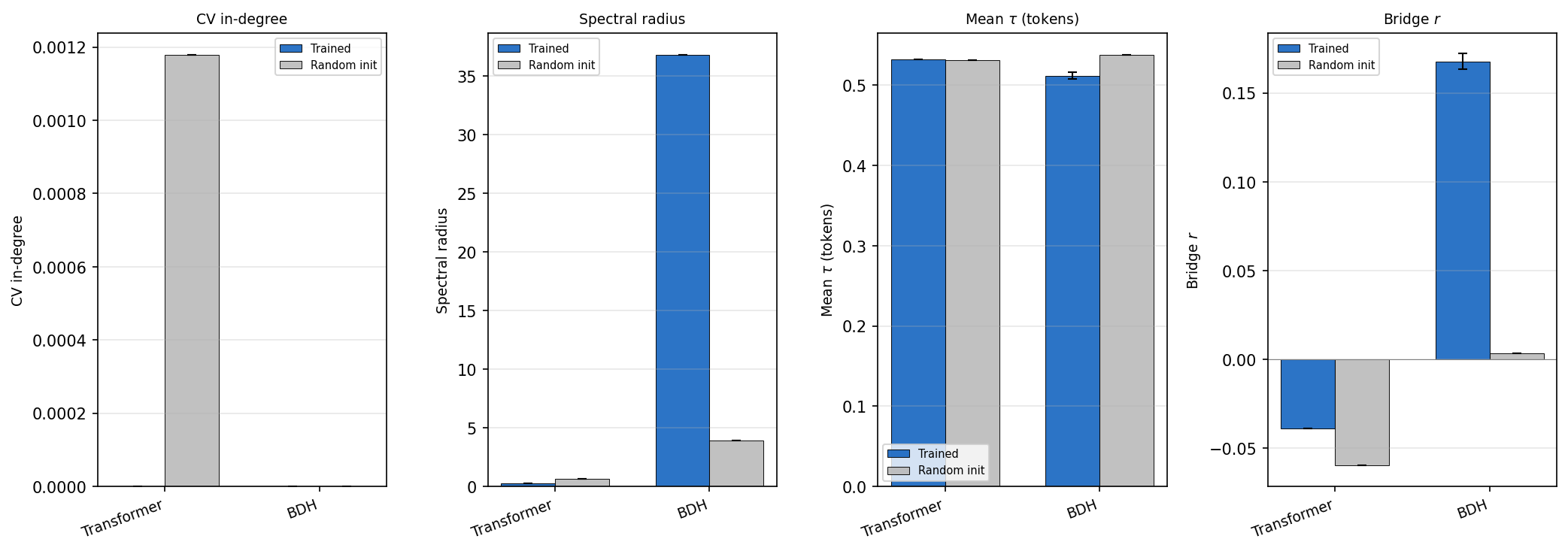}
    \caption{Trained-versus-random control for Transformer and BDH. The plots show CV in-degree, spectral radius, mean timescale $\tau$, and bridge $r$ for trained and random-initialization runs. BDH mean-timescale and bridge bars include sample SD across seeds where available, while other bars are single runs.}
    \label{fig:trained_random_appendix}
\end{figure}

Figure~\ref{fig:two_modes_scatter} provides per-unit scatter diagnostics behind the two-mode bridge profile. Figure~\ref{fig:trained_random_appendix} provides an additional trained-versus-random control summary for Transformer and BDH.

\end{document}